\documentclass[11pt]{article}
\usepackage{mathrsfs}
\usepackage{tikz}
\usetikzlibrary{calc}
\usetikzlibrary{decorations.markings,arrows}
\usepackage{subcaption}

\usepackage{amsmath,amsthm,verbatim,amssymb,amsfonts,amscd, graphicx, float}
\usepackage{graphics}
\usepackage{enumitem}
\usepackage{multirow}
\usepackage{longtable, array}
\usepackage{bbm}
\usepackage{xcolor}
\usepackage[normalem]{ulem}
\usepackage[margin=1in]{geometry}
\usepackage{hyperref}
\hypersetup{hidelinks} 
\usepackage[noabbrev]{cleveref}
\Crefname{subsection}{Subsection}{Subsections}
\Crefname{section}{Section}{Sections}
\Crefname{theorem}{Theorem}{Theorems}
\Crefname{corollary}{Corollary}{Corollaries}
\Crefname{lemma}{Lemma}{Lemmas}
\Crefname{proposition}{Proposition}{Propositions}
\Crefname{definition}{Definition}{Definitions}
\Crefname{remark}{Remark}{Remarks}
\Crefname{claim}{Claim}{Claims}
\Crefname{table}{Table}{Tables}
\Crefname{figure}{Figure}{Figures}
\Crefname{equation}{Equation}{Equations}
\crefname{subsection}{subsection}{subsections}
\crefname{section}{section}{sections}
\crefname{theorem}{theorem}{theorems}
\crefname{corollary}{corollary}{corollaries}
\crefname{lemma}{lemma}{lemmas}
\crefname{proposition}{proposition}{propositions}
\crefname{definition}{definition}{definitions}
\crefname{remark}{remark}{remarks}
\crefname{claim}{claim}{claims}
\crefname{table}{table}{tables}
\crefname{figure}{figure}{figures}
\crefname{equation}{equation}{equations}

\newtheorem{theorem}{Theorem}[section]
\newtheorem{corollary}[theorem]{Corollary}
\newtheorem{lemma}[theorem]{Lemma}

\newtheorem{proposition}[theorem]{Proposition}

\newtheorem{definition}[theorem]{Definition}

\AddToHook{env/corollary/begin}{\crefalias{theorem}{corollary}}
\AddToHook{env/lemma/begin}{\crefalias{theorem}{lemma}}
\AddToHook{env/claim/begin}{\crefalias{theorem}{claim}}
\AddToHook{env/proposition/begin}{\crefalias{theorem}{proposition}}
\AddToHook{env/remark/begin}{\crefalias{theorem}{remark}}
\AddToHook{env/definition/begin}{\crefalias{theorem}{definition}}

\theoremstyle{plain}
\newtheorem*{theorem*}{Theorem}
\newtheorem*{lemma*}{Lemma}
\theoremstyle{definition}
\newtheorem*{definition*}{Definition}
\theoremstyle{plain}
\newtheorem*{corollary*}{Corollary}

\newcommand\restr[2]{{
  \left.\kern-\nulldelimiterspace 
  #1 
  \vphantom{\big|} 
  \right|_{#2} 
  }}

\newcommand{\mathtotext}[1]{\texorpdfstring{$#1$}{TEXT}}

\newcommand{\inner}[2]{\left\langle #1,#2\right\rangle} 

\newcommand{\R}{\mathbb{R}} 

\renewcommand{\Pr}{\mathop{\mathbb P\/}}
\newcommand{\E}{\mathop{\mathbb E\/}}

\newcommand{\indicator}{\mathbbm{1}}

\newcommand{\spn}{\mathrm{span} }

\newcommand{\sn}{{\mathbb{S}^{n-1} }}

\newcommand{\FR}{{\mathrm{FR}_\gamma^n}}
\newcommand{\sdpval}{\operatorname{sdpval}}
\newcommand{\val}{\operatorname{val}}
\newcommand{\diam}{\operatorname{diam}}
\newcommand{\supp}{\operatorname{supp}}
\newcommand{\Ham}{\mathrm{Ham}}
\newcommand{\psg}{p_{\mathrm{sg}}}

\newcommand{\Constraints}{\mathcal{C}}
\newcommand{\CSP}{\operatorname{CSP}}
\newcommand{\PCSP}{\operatorname{PCSP}}
\newcommand{\fiPCSP}{\operatorname{fiPCSP}}

\definecolor{MyDarkBlue}{rgb}{0,0.08,1}
\definecolor{MyDarkGreen}{rgb}{0.02,0.6,0.02}
\definecolor{MyDarkRed}{rgb}{0.8,0.02,0.02}
\definecolor{MyDarkOrange}{rgb}{0.40,0.2,0.02}
\definecolor{MyPurple}{RGB}{111,0,255}
\definecolor{MyRed}{rgb}{1.0,0.0,0.0}
\definecolor{MyGold}{rgb}{0.75,0.6,0.12}
\definecolor{MyDarkgray}{rgb}{0.66, 0.66, 0.66}

\let\revbasecite\cite
\let\revbaseCref\Cref
\let\revbaseeqref\eqref
\newcommand{\revcite}[2][]{\mbox{\revbasecite[#1]{#2}}}
\newcommand{\revCref}[1]{\mbox{\revbaseCref{#1}}}
\newcommand{\reveqref}[1]{\mbox{\revbaseeqref{#1}}}

\newcommand{\revdelmath}[1]{\textcolor{blue}{\sout{\mbox{$\displaystyle #1$}}}}
\newcommand{\revdel}[1]{{%
  \let\cite\revcite
  \let\Cref\revCref
  \let\eqref\reveqref
  \ifmmode
    \text{\revdelmath{#1}}%
  \else
    \textcolor{blue}{\sout{#1}}%
  \fi
}}

\date{}
\begin{document}
\title{\textbf{Multivariate Reverse Hypercontractivity on the Sphere and Robust Hardness of Promise CSPs}}
\author{
Venkatesan Guruswami\thanks{{Departments of EECS and Mathematics, and the Simons Institute for the Theory of Computing, UC Berkeley, Berkeley, CA, 94709, USA. Email: \url{venkatg@berkeley.edu}. Research supported by a Simons Investigator Award and NSF grant CCF-2211972.}}
\and 
Shilun Li\thanks{Department of Mathematics, UC Berkeley, Berkeley, CA, 94720, USA. Supported in part by DOD Advanced Research Projects Agency grant HR0011262E031. Email: \url{shilun@berkeley.edu}.} 
}
\maketitle
\thispagestyle{empty}
\begin{abstract}
We prove a multivariate reverse hypercontractivity inequality on the sphere $\mathbb{S}^{n-1}$. For bounded nonnegative functions $f_1,\ldots,f_k$, we lower-bound the correlated expectation $\mathbb E[\prod_i f_i(X_i)]$ when $(X_1,\ldots,X_k)$ is jointly distributed according to an \textit{interior inductive configuration}, a class that includes simplices on $k$ vertices with any pairwise inner product $r\in(-1/(k-1),1)$. Our inequality extends the two-function reverse hypercontractivity inequality of Guruswami and Li (RANDOM 2025) to arbitrary $k$ functions and implies a multivariate density sphere Ramsey theorem. For measurable sets $A_1,\ldots,A_k\subseteq\mathbb{S}^{n-1}$ of constant positive density, we show that the probability of $X_i\in A_i$ for every $i$ is bounded away from zero in sufficiently high dimensions.

Building on the sphere-coloring framework of Brakensiek, Guruswami, and Sandeep (Discrete Analysis 2025), we apply our multivariate density sphere Ramsey theorem to construct finite integrality gap instances for the basic semidefinite programming (SDP) relaxation of folded idempotent Boolean promise CSPs (fiPCSPs). Using Raghavendra's reduction (STOC 2008), we convert these gaps into Unique Games hardness of robust approximation. We prove that whenever the strong predicate $P$ satisfies a \textit{balanced interior inductive condition}, robust approximation for $\mathrm{fiPCSP}(P,Q)$ is UG-hard for every non-trivial weak predicate $Q$ with $P\subseteq Q\subsetneq \{-1,1\}^k$. Applying this result to the predicate families classified by Austrin, Håstad, and Martinsson (SODA 2026), we establish robust UG-hardness for eight explicit Boolean predicates of arities four and five.
\vspace{0.2in}
\end{abstract}

\section{Introduction}
\subsection{Hardness of Approximation and Sphere Ramsey}
Brakensiek, Guruswami, and Sandeep (BGS)~\cite{brakensiek2023sdps} developed a framework that reduces the UG-hardness of robust approximation for a class of Boolean promise constraint satisfaction problems (PCSPs) to establishing suitable sphere Ramsey statements. In this framework, they used sphere Ramsey theorem to construct integrality gap instances for the basic semidefinite programming (SDP) relaxation of the PCSPs. Raghavendra's hardness framework~\cite{raghavendra2008optimal} then converts these SDP gaps into UG-hardness results for the PCSPs. This connection makes stronger sphere Ramsey theorems a natural route to new hardness results for robust approximation.

The classical sphere Ramsey problem asks whether every finite coloring of $\sn$, for sufficiently large $n$, contains a monochromatic copy of a prescribed geometric configuration. A configuration on the sphere is specified, up to congruence, by its pairwise distances, or equivalently angles or inner products. A configuration $C$ is \emph{sphere Ramsey} if, for every positive integer $s$, there exists $n_0=n_0(C,s)$ such that every $s$-coloring of the unit sphere $\sn\subseteq\mathbb{R}^n$ with $n\geq n_0$ contains a monochromatic congruent copy of $C$. Matou\v{s}ek and R\"odl~\cite{matouvsek1995ramsey} proved that every simplex of circumradius less than $1$ has this property. In particular, this holds for pairs of vectors with any fixed inner product $r\in(-1,1)$.

A stronger variant of the sphere Ramsey problem asks whether \emph{every} measurable coloring set $A\subseteq\sn$ of constant positive density must contain a prescribed geometric configuration, for example, a pair of vectors with prescribed inner product $r$. To understand this question, suppose $A$ has density $\alpha$. If $X$ and $Y$ are independent uniformly distributed vectors, then $\Pr[X\in A,Y\in A]=\alpha^2$. However, if we instead sample a pair $(X,Y)$ uniformly subject to the constraint $\inner{X}{Y}=r$, the vectors are no longer independent, even though each remains uniformly distributed on the sphere. Can we nevertheless guarantee that $\Pr[X\in A,Y\in A]>0$?

In fact, we can ask an even stronger, quantitative question, which we call the \emph{density sphere Ramsey problem}: given a measurable set $A\subseteq\sn$ of density $\sigma(A)$, where $\sigma$ denotes the uniform probability measure on $\sn$, and sample $(X,Y)$ uniformly subject to the constraint $\inner{X}{Y}=r$, can we lower-bound the probability $\Pr[X\in A,Y\in A]$ in terms of $\sigma(A)$? For orthogonal pairs, Regev and Klartag~\cite{regev2011quantum} established such a density sphere Ramsey theorem:
\[
\Pr_{\substack{{X},{Y}\in\sn\\\inner{{X}}{{Y}}=0}}[{X}\in A,{Y}\in A]
\geq 0.9\,\sigma(A)^2,
\]
valid for every measurable set $A\subseteq\sn$ with $\sigma(A)\geq C\exp(-cn^{1/3})$, where $C$ and $c$ are universal constants. In particular, this result not only guarantees the existence of orthogonal pairs in sets of sufficiently large density, but also shows that the probability of finding such pairs is comparable to the independent-sampling probability $\sigma(A)^2$.

The density bound of Regev and Klartag was a key component in their proof of an $\Omega(n^{1/3})$ lower bound on the classical communication complexity of the Vector in Subspace Problem (VSP). As a consequence, they resolved a longstanding question posed by Raz~\cite{raz1999exponential}, establishing an exponential separation between quantum one-way and classical two-way communication complexity. Their result demonstrates the usefulness of quantitative density guarantees for spherical configurations beyond extremal geometry. 

Guruswami and Li~\cite{guruswami2025density} extended the result of Regev and Klartag from orthogonal pairs to pairs with arbitrary fixed inner products $r\in(-1,1)$. They showed their sphere Ramsey theorem on vector pairs by proving a two-function \emph{reverse hypercontractivity inequality} for the spherical average operator $(A_r f)(x)=\E_{y:\inner{x}{y}=r}[f(y)]$. For a measurable set $A\subseteq\sn$ of density $\alpha$, their inequality yields
\[ \Pr[X\in A,Y\in A] \geq \alpha^{2/(1-|r|)}-O_r(\alpha/n), \]
where $(X,Y)$ is a uniformly random pair with inner product $r$.

Guruswami and Li~\cite{guruswami2025density} also extended their result to configurations of $k$ vectors, establishing a single-set density sphere Ramsey theorem for \emph{interior inductive configurations}, a recursively defined family of configurations of $k$ vectors (\Cref{def: inductive configuration}). Their theorem lower-bounds the probability that all vertices of a random copy lie in the same measurable set $A$. Our integrality gap construction uses a multivariate version that lower-bounds $\Pr[X_i\in A_i\ \forall\,i]$ for different measurable sets $A_1,\ldots,A_k\subseteq\sn$ in terms of their densities.

In this paper, we extend the two-function reverse hypercontractivity inequality of Guruswami and Li to a multivariate setting, lower-bounding the correlated expectation $\mathbb E[\prod_i f_i(X_i)]$ when $(X_1,\ldots,X_k)$ is jointly distributed according to an \textit{interior inductive configuration} (\Cref{def: inductive configuration}). Specializing the functions to indicators gives the corresponding multivariate density sphere Ramsey theorem, which lower-bounds $\Pr[X_1\in A_1,\ldots,X_k\in A_k]$ for different measurable sets $A_1,\ldots,A_k\subseteq\sn$. We use this strengthening within the BGS framework to establish new UG-hardness results for robust approximation of Boolean promise CSPs, which we will show in \Cref{sec: fipcsp} and \Cref{sec: small arity predicates}.

\subsection{Hypercontractivity and Reverse Hypercontractivity}

On the Boolean hypercube, analogous avoidance and Ramsey-type problems have been extensively studied. The Frankl--R\"{o}dl theorem~\cite{frankl1987forbidden} is a foundational result on forbidden distances in the Boolean hypercube. It states that for any fixed \( 0 < \gamma < 1 \), assuming \( (1 - \gamma)n \) is even, if a set \( A \subseteq \{-1,1\}^n \) contains no pair of distinct points at Hamming distance exactly \( (1 - \gamma)n \), then the fractional size of \( A \) must be exponentially small. That is, there exists a constant \( \epsilon = \epsilon(\gamma) < 1 \) such that
\[
|A|/2^{n} \leq \epsilon^n.
\]
The corresponding Frankl–R\"{o}dl graph \( \FR \) is defined on vertex set \( \{-1,1\}^n \) consisting of edges between points at Hamming distance \( (1 - \gamma)n \), with the Frankl-R\"{o}dl theorem bounding the independence number of this graph.

The theorem implies that, for a suitable constant $\epsilon(\gamma)<1$, every $A\subseteq\{-1,1\}^n$ with $|A|/2^n>\epsilon(\gamma)^n$ satisfies
\[
\Pr_{\substack{{X}, {Y} \in \{-1,1\}^n \\ \inner{{X}}{{Y}} = (2\gamma - 1)n}}[{X} \in A, {Y} \in A] > 0.
\]

Thus, on the Boolean hypercube, the Frankl--R\"odl theorem guarantees the existence of prescribed pairs even for sets of exponentially small density. A natural strengthening is to obtain a quantitative lower bound on the probability of such pairs in terms of the density of the set. This connection between distance avoidance problems and quantitative probability bounds motivates the use of reverse hypercontractivity.

Hypercontractivity quantifies how a noise operator ``smooths out'' a function by mapping $L^p$ contractively into $L^q$ space where $p<q$. On the Boolean hypercube $\{-1,+1\}^n$, the canonical example is the \emph{Bonami--Beckner noise operator} $T_\rho$ ($0\leq\rho\leq 1$):
\[
  T_\rho f(x) \;=\; \E[f({Y})], \qquad {Y}\sim_\rho x,
\]
where each coordinate ${Y_i}$ independently equals $x_i$ with probability $(1+\rho)/2$ and $-x_i$ otherwise. The sharp hypercontractive inequality of Bonami--Beckner--Gross~\cite{bonami1970etude,beckner1975inequalities,gross1975logarithmic} states
\[
  \|T_\rho f\|_q \;\leq\; \|f\|_p \qquad \text{whenever }\rho\leq\sqrt{\frac{p-1}{q-1}},\quad 1<p<q<\infty,
\]
and is tightly linked to the log-Sobolev inequality~\cite{gross1975logarithmic}.

Equivalently, let $({X},{Y})\sim_\rho$ denote the joint distribution obtained by drawing ${X}$ uniformly and then drawing ${Y}\sim_\rho {X}$. After reparametrizing the exponents by H\"older duality, hypercontractivity has the symmetric two-function formulation
\[
  \left|\E_{({X},{Y})\sim_\rho}[f({X})g({Y})]\right|
  \;\leq\; \|f\|_p\,\|g\|_q
  \qquad\text{whenever }
  \rho\leq\sqrt{(p-1)(q-1)},\quad p,q\in (1,\infty).
\]

Reverse hypercontractivity, introduced by Borell~\cite{borell1982positivity}, is the complementary lower-bound phenomenon at exponents less than 1. On the hypercube, for every nonnegative $f$,
\[
  \|T_\rho f\|_q \;\geq\; \|f\|_p \qquad \text{whenever } \rho\leq\sqrt{\frac{1-p}{1-q}},\quad -\infty<q<p<1.
\]
Equivalently, for nonnegative $f,g$, it states
\[
  \E_{({X},{Y})\sim_\rho}[f({X})g({Y})]
  \;\geq\; \|f\|_p\,\|g\|_q
  \qquad\text{whenever }
  \rho\leq\sqrt{(1-p)(1-q)},\quad p,q\in (0, 1).
\]

Benabbas, Hatami, and Magen~\cite{benabbas2012isoperimetric} used reverse hypercontractivity to prove a density version of the Frankl--R\"odl theorem on the hypercube $\{-1,+1\}^n$. For $A\subseteq\{-1,+1\}^n$, write $\sigma(A):=|A|/2^n$ for its normalized measure. For fixed $0<\alpha\leq1$ and $0<\rho<1$, along dimensions for which $d=(1-\rho)n/2$ is an even integer, every set $A$ with $\sigma(A)\geq\alpha$ satisfies
\[
  \Pr_{\inner{{X}}{{Y}}=\rho n}[{X}\in A,\ {Y}\in A]
  \geq
  2\left(\frac{\alpha}{2}\right)^{2/(1-\rho)}
  -o_{\alpha,\rho}(1),
\]
where the probability is uniform over the indicated slice. The even-distance condition is necessary for the hypercube as a parity class has density $1/2$ and contains no pair at odd Hamming distance. Benabbas, Hatami, and Magen used this result to construct SDP integrality gaps for Vertex Cover.

On $\sn$, Guruswami and Li~\cite{guruswami2025density} prove a spherical analogue of two-function reverse hypercontractivity (see \Cref{thm: two function reverse hypercontractivity} for formal statement).

\begin{theorem*}
For every $r\in(-1,1)$ and nonnegative $f,g\in L^2(\sn)$,
\[
\E_{\inner{{X}}{{Y}}=r}[f({X})g({Y})]
\geq
\|f\|_p\|g\|_p
-O_r(1/n)\|f\|_2\|g\|_2.
\]
for every $0<p\leq 1-|r|$.
\end{theorem*}

Applying this to indicator functions yields the density sphere Ramsey corollary for vector pairs:

\begin{corollary*}
For any measurable sets $A,B\subseteq \sn$ and any $r\in (-1,1)$,
\[
\Pr_{\inner{X}{Y}=r}[X\in A,Y\in B]\geq (\sigma(A)\sigma(B))^{1/(1-|r|)}-{O_r\left(\frac{\sqrt{\sigma(A)\sigma(B)}}{n}\right)}.
\]
\end{corollary*}

\subsection{Main Contributions}
Our first main result is a multivariate reverse hypercontractivity inequality and multivariate density sphere Ramsey for every interior inductive configuration on the sphere. This strengthens the two-function reverse hypercontractivity inequality of Guruswami and Li~\cite{guruswami2025density}, allowing different nonnegative functions at the $k$ coordinates of an interior inductive configuration. See \Cref{thm: k function reverse hypercontractivity} and \Cref{cor: density sphere ramsey multiple set} for the formal statements.

\begin{theorem*}[Informal]
Let $R=R(r_1,\ldots,r_{k-1})$ be an interior inductive configuration on $(\sn)^k$. There is a constant $c_R=c(R)>0$ such that for every $0<p\leq c_R$ and all bounded measurable functions $f_1,\ldots,f_k:\sn\to[0,\infty)$,
\[
  \E_{({X_1},\ldots,{X_k})\sim R}\!\left[\prod_{j=1}^k f_j({X_j})\right] \;\geq\; \prod_{j=1}^k\|f_j\|_p \;-\; O_R\!\left(\tfrac{1}{n}\right)\prod_{j=1}^k\|f_j\|_\infty.
\]
\end{theorem*}

Specializing the functions to indicators gives the corresponding multivariate density sphere Ramsey theorem: for any measurable sets $A_1,\ldots,A_k\subseteq\sn$,
\[
  \Pr_{({X_1},\ldots,{X_k})\sim R}[{X_j}\in A_j\ \forall\, j] \;\geq\; \prod_{j=1}^k\sigma(A_j)^{1/p} \;-\; O_R(1/n).
\]

Building on the sphere-coloring framework of Brakensiek, Guruswami, and Sandeep~\cite{brakensiek2023sdps}, together with Raghavendra's Unique Games hardness framework~\cite{raghavendra2008optimal}, we show that when the strong predicate of a folded idempotent Boolean promise CSP admits a \emph{balanced interior inductive configuration} (\Cref{def: inductive predicate}), our density sphere Ramsey theorem yields finite integrality gaps for the basic semidefinite programming relaxation, which in turn imply Unique Games hardness of robust approximation. See \Cref{thm: no robust algo from interior R} for the formal statement.

\begin{theorem*}[Informal]
Let $P\subseteq Q\subsetneq\{-1,+1\}^k$ be predicates of arity $k$. If \(P\) is balanced interior inductive, then robust approximation for $\fiPCSP(P, Q)$ is UG-hard.
\end{theorem*}

Austrin, Håstad, and Martinsson (AHM)~\cite{austrin2026usefulness} studied the \emph{promise-usefulness} of Boolean predicates. Applying this criterion to the predicate families classified by Austrin, H{\aa}stad, and Martinsson, we obtained eight explicit robust UG-hardness results for Boolean predicates of arities four and five. See \Cref{thm: austrin new}.

\section{Multivariate reverse hypercontractivity}
\label{sec: multivariate RHC}

\subsection{Preliminaries}
\label{subsec:spherical-preliminaries}
For $n\geq3$, let $\sn$ be the unit sphere, equipped with its uniform probability measure $\sigma$, normalized by $\sigma(\sn)=1$. We use the Euclidean inner product $\inner{x}{y}:=\sum_{i=1}^n x_i y_i$ and the Euclidean norm $\|x\|_2:=\sqrt{\inner{x}{x}}$. Expectations of functions on the sphere are taken with respect to $\sigma$ unless another distribution is specified.

\begin{definition}[$L^p$ Means]
\label{def: lp quasi norm}
Let $(\Omega,\mathcal F,\sigma)$ be a probability space. For a real-valued measurable function $f$ on $\Omega$ and $0<p<\infty$, define
\[
  \|f\|_p:=\bigl(\E[|f|^p]\bigr)^{1/p},\qquad
  \|f\|_\infty:=\operatorname*{ess\,sup}_{x\sim\sigma}|f(x)|.
\]
For strictly positive $f$ and $p\leq0$, define
\[
  \|f\|_p:=\begin{cases}
    \bigl(\E[f^p]\bigr)^{1/p},&p<0,\\[2pt]
    \exp\bigl(\E[\log f]\bigr),&p=0.
  \end{cases}
\]
Extending the notation to nonnegative $f$ and $p\leq0$, we use the limiting convention $\|f\|_p:=\lim_{\epsilon\downarrow0}\|f+\epsilon\|_p$, with $\exp(-\infty)=0$. For nonnegative functions, these quantities are called $L^p$ means; for $p\geq1$, they agree with the usual $L^p$ norms. All expectations and norms are taken with respect to $\sigma$.
\end{definition}

The space of square-integrable functions $L^2(\mathbb{S}^{n-1})$ admits an orthonormal basis of spherical harmonics $\{Y_{\ell, m}\}$, indexed by degree $\ell \geq0$ and $1\leq m \leq C(\ell,n)$, where
\[
C(\ell, n) = \binom{\ell+n-2}{\ell} + \binom{\ell+n-3}{\ell-1}.
\]

For $f,g\in L^2(\sn)$, write the $L^2$ inner product $\inner{f}{g}:=\E[fg]$.  Using the spherical harmonic basis, every $f\in L^2(\sn)$ admits the decomposition $f=\sum_{\ell,m}\widehat{f}_{\ell,m}Y_{\ell,m}$ with $\widehat{f}_{\ell,m}:=\langle f,Y_{\ell,m}\rangle$. Each $Y_{\ell, m}$ is the restriction to $\mathbb{S}^{n-1}$ of a harmonic homogeneous polynomial of degree $\ell$ on $\R^n$. We denote by $\mathcal{S}_{\ell} \subseteq L^2(\mathbb{S}^{n-1})$ the finite-dimensional subspace spanned by spherical harmonics of degree $\ell$:
\[
\mathcal{S}_\ell := {\spn} \{ Y_{\ell,1}, \dotsc, Y_{\ell,C(\ell,n)} \}.
\]
Notably, $\mathcal{S}_0$ consists of the constant functions.

\subsection{Inductive Configurations}
\label{subsec: inductive configurations}

\begin{definition}[Inductive Configuration]
\label{def: inductive configuration}
{
For $k\geq2$ and parameters $r_1,\ldots,r_{k-1}\in\R$, define the \emph{staircase matrix} $G=G(r_1,\ldots,r_{k-1})\in\R^{k\times k}$ by
\[
  G_{ii}:=1,\qquad G_{ij}:=r_i\quad\text{for }i<j,\qquad G_{ji}:=G_{ij},
  \qquad
  G=
  \begin{pmatrix}
    1     & r_1   & r_1   & \cdots & r_1     \\
    r_1   & 1     & r_2   & \cdots & r_2     \\
    r_1   & r_2   & 1     & \cdots & r_3     \\
    \vdots&       &       & \ddots & \vdots  \\
    r_1   & r_2   & r_3   & \cdots & 1
  \end{pmatrix}
\]
For $n\geq k$ and a positive semidefinite staircase matrix $G$, we define the \emph{inductive configuration} $R(r_1,\ldots,r_{k-1})$ on $(\sn)^k$ to be the unique orthogonally invariant distribution on tuples $({X_1},\ldots,{X_k})$ whose Gram matrix is $G$. Equivalently, fix vectors $u_1,\ldots,u_k\in\sn$ with Gram matrix $G$, sample a Haar-uniform orthogonal transformation $U\in O(n)$, and set ${X_i}=Uu_i$ for each $i$. Then $({X_1},\ldots,{X_k})$ is distributed according to $R(r_1,\ldots,r_{k-1})$. An inductive configuration is \emph{interior} if $G\succ 0$ and \emph{boundary} if $G$ is positive semidefinite but singular.
}
\end{definition}

The symmetric case $r_1=\cdots=r_{k-1}=r$ is the simplex configuration on $k$ vertices with common pairwise inner product $r$. Its Gram matrix is positive semidefinite exactly for $r\in[-1/(k-1),1]$, and positive definite for $r\in(-1/(k-1),1)$. At the boundary point \(r=-1/(k-1)\), this is the centered regular \((k-1)\)-simplex. At the other boundary point, \(r=1\), the configuration collapses to \(X_1=\cdots=X_k\).

The term ``inductive'' refers to the following recursive sampling rule. For an interior configuration, $r_1\in(-1,1)$. Draw ${X_1}$ uniformly from $\sn$ and, conditional on ${X_1}$, write
{
\[
  {X_i}=r_1{X_1}+\sqrt{1-r_1^2}\,{\tilde X_i}\qquad(i\geq2),
\]
}
where $({\tilde X_2},\ldots,{\tilde X_k})$ is an inductive configuration on the equatorial sphere ${X_1}^\perp\cap\sn$, with level-$1$ parameters
{
\[
  \tilde r^{(1)}_i:=\frac{r_i-r_1^2}{1-r_1^2}\qquad(i=2,\ldots,k-1).
\]
}

\begin{proposition}[Recursive Characterization of Inductive Configurations]
\label{prop: interior iff tilde}
Define the $j$th-level parameters by $\tilde r^{(0)}_i:=r_i$ and 
\[
  \tilde r^{(j+1)}_i
  :=\frac{\tilde r^{(j)}_i-\bigl(\tilde r^{(j)}_{j+1}\bigr)^2}
          {1-\bigl(\tilde r^{(j)}_{j+1}\bigr)^2}
  \qquad(0\leq j\leq k-3,\ j+2\leq i\leq k-1).
\]
Then $G\succ0$ if and only if $\tilde r_i^{(j)}\in(-1,1)$ for every $0\leq j\leq k-2$ and $j+1\leq i\leq k-1$.
\end{proposition}

Indeed, taking the Schur complement of the first diagonal entry gives
\[
  G/G_{11}
  =(1-r_1^2)G\!\left(
  \frac{r_2-r_1^2}{1-r_1^2},\ldots,
  \frac{r_{k-1}-r_1^2}{1-r_1^2}
  \right).
\]
Thus $G\succ0$ if and only if $|r_1|<1$ and the normalized staircase matrix is positive definite. Iterating this equivalence proves the proposition; at each level, positive definiteness of the remaining correlation matrix also forces every one of its off-diagonal entries to lie in $(-1,1)$. The interior case is precisely the one in which every normalized parameter remains strictly between $-1$ and $1$ throughout the recursion. We work with interior inductive configurations unless stated otherwise.

\subsection{Spherical Operators}
\label{subsec: analytic preliminaries}

Two operators on $L^2(\sn)$ underlie the arguments in this section: the geometric \emph{spherical average operator} $A_r$, which averages a function over a fixed-inner-product slice of the sphere, and the spectrally defined \emph{Poisson semigroup} $P_t$.

\begin{definition}[Spherical Average Operator]
\label{def: spherical average}
For $r\in(-1,1)$ and $f\in L^2(\sn)$, the \emph{spherical average operator} $A_r$ is defined by
\[
  (A_r f)({x}) \;:=\; \E[f({Y})\mid \inner{{x}}{{Y}} = r],
\]
i.e., the conditional expectation of $f({Y})$ over the slice $\{{y}\in\sn:\inner{{x}}{{y}}=r\}$ with respect to the uniform measure on that slice.
\end{definition}

Guruswami and Li~\cite[Lemma~2.1]{guruswami2025density} showed that the spherical harmonics $Y_{\ell,m}$ are eigenfunctions of $A_r$ with eigenvalues $G_{\ell,n}(r)$, i.e.,
\[
A_r Y_{\ell,m}=G_{\ell,n}(r)Y_{\ell,m},
\]
where $G_{\ell,n}$ is the degree-$\ell$ Gegenbauer polynomial normalized by $G_{\ell,n}(1)=1$ (see, e.g.,~\cite{muller2006spherical}), given by
\[
G_{\ell,n}(r)=\E\left[\left(r+iX_1\sqrt{1-r^2}\right)^\ell\right],
\]
with $X=(X_1,\ldots,X_{n-1})$ uniformly distributed on $\mathbb{S}^{n-2}$ and $X_1$ denoting any fixed coordinate.

\begin{definition}[Poisson Semigroup]
\label{def: poisson semigroup}
The \emph{Poisson semigroup} $(P_t)_{t\geq 0}$ on $L^2(\sn)$ is the Markov semigroup defined spectrally by
\[
  P_t f \;:=\; \sum_{\ell,m} e^{-\ell t}\,\widehat{f}_{\ell,m}\,Y_{\ell,m}.
\]
Equivalently, for $t>0$, as shown in~\cite{beckner1992sobolev},
$$P_t f({x})=\E_{{Y}\sim\sigma}\!\bigl[K_{e^{-t}}({x},{Y})\,f({Y})\bigr]$$ for the classical Poisson kernel on $\sn$
$$K_r({x}, {y}) = \frac{1 - r^2}{\|{x}-r{y}\|_2^n}.$$
\end{definition}

When $r>0$, the eigenvalues of $A_r$ are close to the eigenvalues of $P_t$ where $t=-\log |r|$. However, for $r<0$, the eigenvalues of odd degree differ by a sign. Antipodal reflection  preserves every $L^p$ mean, and acts on degree-$\ell$ harmonics by multiplication by $(-1)^\ell$, accounting for the sign difference. Let $\iota:\sn\to\sn$ be the antipodal map $\iota(x):=-x$. For a function $f$ on $\sn$ and $r\in(-1,1)$, define its sign-dependent reflection by
\[
  f^{[r]}:=\begin{cases}
    f,&r\geq0,\\
    f\circ\iota,&r<0.
  \end{cases}
\]
Antipodal reflection preserves $\sigma$ and every $L^p$ mean, so $\|f^{[r]}\|_p=\|f\|_p$. We will compare $A_r f$ with $P_t f^{[r]}$.

We use the following unified proximity bound. Its nonzero case is the operator comparison of Guruswami and Li~\cite[Lemma~3.2]{guruswami2025density}; its orthogonal case follows from the spectral estimates of Regev and Klartag~\cite[Section~5, proof of Theorem~5.2]{regev2011quantum}.

\begin{lemma}[$L^2$ Proximity Bound]
\label{lem: unified Ar Pt proximity}
For every $r\in(-1,1)$ and $f\in L^2(\sn)$, the following hold:
\begin{itemize}
    \item If $r\in(-1,1)\setminus\{0\}$, set $t:=-\log|r|$. Then
    \[
      \|A_r f-P_tf^{[r]}\|_2=O_r\!\left(\tfrac1n\right)\|f\|_2.
    \]
    \item If $r=0$, then
\[
  \bigl\|A_0 f-\E[f]\bigr\|_2
  \leq \frac{1}{n-1}\|f\|_2
  =O\!\left(\tfrac1n\right)\|f\|_2.
\]
\end{itemize}
\end{lemma}

\begin{proof}
For $r\neq0$, the bound is~\cite[Lemma~3.2]{guruswami2025density}, with antipodal reflection accounting for the sign when $r<0$.

In the case where $r=0$, for each spherical harmonic degree $\ell$, write $f_\ell:=\sum_{m=1}^{C(\ell,n)}\widehat f_{\ell,m}Y_{\ell,m}$ for the projection of $f$ onto $\mathcal S_\ell$. So we can express $f=\sum_{\ell\geq0}f_\ell$ for its spherical-harmonic decomposition, with $f_0=\E[f]$. Let $G_{\ell,n}$ denote the degree-$\ell$ Gegenbauer polynomial normalized by $G_{\ell,n}(1)=1$. Regev--Klartag~\cite[Section~5, proof of Theorem~5.2]{regev2011quantum} showed that $A_0$ is diagonal in the spherical-harmonic basis, acting on degree-$\ell$ harmonics by multiplication by the scalar $G_{\ell,n}(0)$:
\[
    A_0 f = \sum_{\ell\geq 0}G_{\ell,n}(0)f_\ell,
\]
with $G_{\ell,n}(0)=0$ for odd $\ell$ and $|G_{\ell,n}(0)|\leq 1/(n-1)$ for even $\ell\geq 2$. Hence
\[
  \|A_0 f-\E[f]\|_2^2 \;=\; \sum_{\ell\geq 1}|G_{\ell,n}(0)|^2\,\|f_\ell\|_2^2 \;\leq\; \frac{1}{(n-1)^2}\,\|f\|_2^2.
\]

\end{proof}

The second analytic ingredient is reverse hypercontractivity for $P_t$. Guruswami and Li derived it by combining Beckner's log-Sobolev inequality for the Poisson semigroup~\cite{beckner1992sobolev} with the principle, due to Mossel, Oleszkiewicz, and Sen~\cite{mossel2013reverse}, that a log-Sobolev inequality implies reverse hypercontractivity.

\begin{lemma}[{\cite[Lemmas~3.3 and~3.4]{guruswami2025density}}]
\label{lem: Pt reverse HC}
Let $(P_t)_{t\geq 0}$ be the Poisson semigroup on $\sn$. For all $q<p<1$ and every nonnegative $f\in L^2(\sn)$,
\[
  \|P_t f\|_q \;\geq\; \|f\|_p \qquad \text{whenever}\qquad t\;\geq\;\tfrac{1}{2}\log\frac{1-q}{1-p}.
\]
\end{lemma}

Together, these estimates let us replace $A_r f$ by $P_tf^{[r]}$ when $r\neq0$, or by the constant $\E[f]$ when $r=0$, at a cost of $O_r(1/n)$ in $L^2$.

\subsection{Two-function reverse hypercontractivity}
\label{subsec: two function base}

The base case of our multivariate induction is the following theorem of Guruswami and Li~\cite[Theorem~3.5]{guruswami2025density}.

\begin{theorem}[Two-Function Reverse Hypercontractivity]
\label{thm: two function reverse hypercontractivity}
\label{cor: unified two function base}
For every $r\in(-1,1)$, all nonnegative $f,g\in L^2(\sn)$, and every $0<p\leq1-|r|$,
\[
  \E_{\inner{{X}}{{Y}}=r}[f({X})g({Y})]
  \geq\|f\|_p\|g\|_p
  -O_r\!\left(\tfrac1n\right)\|f\|_2\|g\|_2.
\]
\end{theorem}

\subsection{The Threshold \mathtotext{c_R}\ and Its Lower Bounds}
\label{subsec: ck constants}

The multivariate reverse hypercontractivity inequality holds for every $p$ satisfying $0<p\leq c_R$, where the threshold $c_R$ from \Cref{def: ck constants} depends on the parameters of the inductive configuration $R(r_1,\ldots,r_{k-1})$. For $k=2$, the threshold is the sharp value $1-|r|$ from \Cref{thm: two function reverse hypercontractivity}. For $k\geq 3$, we define $c_k$ recursively: each inductive step imposes an additional semigroup-time condition on $p$, given the inner constant $c_{k-1}$. This condition simplifies to a quadratic inequality in $p$ where $c_k$ is the smaller root of the quadratic. The precise definition is \Cref{def: ck constants}. We do not claim that \(c_R\) is sharp. It suffices to show that $c_R>0$ throughout the interior parameter region, so that \Cref{thm: k function reverse hypercontractivity} is non-vacuous. We verify positivity by exhibiting two explicit lower bounds, proved in \Cref{prop: ck general,prop: ck symmetric} at the end of this section.

\begin{definition}[Reverse Hypercontractivity Threshold]
\label{def: ck constants}
Set $c_2(r_1) := 1-|r_1|$ for $r_1\in(-1,1)$. For $k\geq 3$, given an interior inductive configuration $R(r_1,\ldots,r_{k-1})$, define
\begin{equation}\label{eq: ck constants}
  c_k(r_1,\ldots,r_{k-1}) \;:=\; \psg^{(k-1)}(r_1,q),
\end{equation}
where
\[
  q \;:=\; c_{k-1}(\tilde r^{(1)}_2,\ldots,\tilde r^{(1)}_{k-1}),
  \qquad
  \tilde r^{(1)}_i \;:=\; \frac{r_i-r_1^2}{1-r_1^2} \quad (i=2,\ldots,k-1),
\]

and $\psg^{(m)}(r_1,q)$ is the smaller root of $\phi_m(p)=0$, where
\begin{equation}\label{eq: phi_m definition}
  \phi_m(p) \;:=\; p^2 - p\bigl(1 + q(1-r_1^2) + mr_1^2\bigr) + q(1-r_1^2).
\end{equation}
The root can be expressed explicitly as
\[
\begin{aligned}
\psg^{(m)}(r_1,q)
=
\frac{1}{2}\Bigl(
  1+q(1-r_1^2)+mr_1^2
  -\sqrt{\bigl(1+q(1-r_1^2)+mr_1^2\bigr)^2-4q(1-r_1^2)}
\Bigr).
\end{aligned}
\]
Since $\phi_m(0)=q(1-r_1^2)>0$ and $\phi_m(q)=q\,r_1^2\bigl(q-(m+1)\bigr)\leq0$, this root lies in $(0,q]$. For \(R=R(r_1,\ldots,r_{k-1})\), we write \(c_R:=c_k(r_1,\ldots,r_{k-1})\).
\end{definition}

Note that $c_k\leq 1$: by induction, $c_2=1-|r_1|\leq 1$, and for $k\geq 3$, $c_k=\psg^{(k-1)}\leq q\leq 1$. The following proposition establishes a lower bound on $c_k$ for every interior inductive configuration, so that \Cref{thm: k function reverse hypercontractivity} is non-vacuous:

\begin{proposition}[General Lower Bound for \mathtotext{c_R}]
\label{prop: ck general}
Let $R:=R(r_1,\ldots,r_{k-1})$ be an interior inductive configuration, and define parameters $\tilde r^{(j)}_i$ as in \Cref{prop: interior iff tilde}. Then
\[
  c_R \;\geq\;
  \prod_{j=0}^{k-2}\frac{1-|\tilde r^{(j)}_{j+1}|}{1+(k{-}2{-}j)\,|\tilde r^{(j)}_{j+1}|}.
\]
In particular, writing $r^* := \max_{0\leq j\leq k-2}|\tilde r^{(j)}_{j+1}|$,
\[
  c_R \;\geq\; \left(\frac{1-r^*}{1+(k-2)r^*}\right)^{\!k-1}.
\]
\end{proposition}

\begin{proof}
The key ingredient is the following \emph{semigroup lower bound}: for all $m\geq 2$, $r_1\in(-1,1)$, and $q\in(0,1]$,
\begin{equation}\label{eq: semigroup lower bound}
  \psg^{(m)}(r_1,q) \;\geq\; \frac{q(1-|r_1|)}{1+(m-1)|r_1|}.
\end{equation}
To prove~\eqref{eq: semigroup lower bound}, set $D:=1+(m-1)|r_1|$ and $p_0:=q(1-|r_1|)/D$. Substituting into~\eqref{eq: phi_m definition}, a direct expansion yields the factorization
\[
  D^2\,\phi_m(p_0)
  = q|r_1|(1-|r_1|)
  \bigl[D(m-|r_1|) - q(1-|r_1|)\bigl(m+(m-1)|r_1|\bigr)\bigr].
\]
Since $q(1-|r_1|)\leq 1-|r_1|$, we have
\begin{align*}
  &D(m-|r_1|) - q(1-|r_1|)\bigl(m+(m-1)|r_1|\bigr)
  \\
  \geq\;& D(m-|r_1|) - (1-|r_1|)\bigl(m+(m-1)|r_1|\bigr)
  \\
  =\;& m(m-1)|r_1|
  \\
  \geq\;& 0.
\end{align*}
Thus $\phi_m(p_0)\geq 0$. Hence $p_0\leq \psg^{(m)}(r_1,q)$, proving~\eqref{eq: semigroup lower bound}.

The main bound then follows by strong induction on $k$. For $k=2$, the claimed product equals $1-|r_1|=c_2(r_1)$. Now assume $k\geq3$. By \eqref{eq: semigroup lower bound} applied at level $k$ (with $r_1=\tilde r^{(0)}_1$),
\[
  c_k \;=\; \psg^{(k-1)}(r_1,q)
  \;\geq\; \frac{q\,(1-|\tilde r^{(0)}_1|)}{1+(k-2)|\tilde r^{(0)}_1|}.
\]
Applying the inductive hypothesis to the level-$1$ configuration $R(\tilde r^{(1)}_2,\ldots,\tilde r^{(1)}_{k-1})$ gives
\[
  q \;\geq\; \prod_{j=1}^{k-2}\frac{1-|\tilde r^{(j)}_{j+1}|}{1+(k{-}2{-}j)\,|\tilde r^{(j)}_{j+1}|},
\]
and multiplying the two bounds yields the claim.
\end{proof}

For the simplex configuration on $k$ vertices with pairwise inner product $r\in(-\frac{1}{k-1},1)$, we obtain the following simple explicit bounds:

\begin{proposition}
\label{prop: ck symmetric}
Consider the symmetric case $R:=R(r,\ldots,r)$, then:
\begin{enumerate}
  \item For $r\in(0,1)$,
  \[
    c_R \;\geq\; (1-r)^{k-1}.
  \]
  \item For $r\in\left(-\tfrac{1}{k-1},\;0\right)$,
  \[
    c_R \;\geq\; \bigl(1-(k-1)|r|\bigr)^{k-1}.
  \]
\end{enumerate}
\end{proposition}

\begin{proof}
In the case where $r>0$, set $a:=1-r$ and $\mu:=1/(1-r^2)\geq1$. Denote the common level-$1$ parameter by $\tilde r:=r/(1+r)$; thus $1-\tilde r=a\mu$ (\Cref{prop: interior iff tilde}). We proceed by strong induction on $k$. The base $k=2$ is immediate since $c_2(r)=1-r=a$. For $k\geq3$, set $m:=k-1$, and let the inductive hypothesis at $\tilde r$ give
\[
  q \;:=\; c_{k-1}(\tilde r,\ldots,\tilde r)
  \;\geq\; (1-\tilde r)^{m-1}
  \;=\; (a\mu)^{m-1}.
\]

We need to show that the semigroup root satisfies $c_k=\psg^{(m)}(r,q)\geq a^m$. Since $\partial\phi_m/\partial q=(1-r^2)(1-p)>0$ for $p<1$, and $\partial\phi_m/\partial p<0$ at the smaller root, implicit differentiation gives $d\psg^{(m)}/dq=-(\partial_q\phi_m)/(\partial_p\phi_m)>0$. Thus, it suffices to verify that
\[
  \Psi(m)
  \;:=\; \phi_m(a^m)\big|_{q=(a\mu)^{m-1}}
  \;\geq\; 0.
\]
Substituting into \eqref{eq: phi_m definition}, a direct computation gives
\begin{align*}
  \Psi(m)
  \;&=\; a^{2m}
  -a^m\bigl(1+a^{m-1}\mu^{m-2}+mr^2\bigr)
  +a^{m-1}\mu^{m-2}
  \;=\; a^{m-1}F(m),
  \\
  \text{where}\qquad
  F(m)
  \;&:=\; (1-a^m)(\mu^{m-2}-a)-ma r^2.
\end{align*}
It therefore suffices to show $F(m)\geq0$ for all $m\geq2$. At the base,
\[
  F(2)\;=\;r^3\;>\;0.
\]
Using $\mu-1=r^2\mu$ and $1-a\mu=ra\mu$, a direct expansion gives
\[
  F(m+1)-F(m)
  \;=\;r\bigl[
    r(\mu^{m-1}-a)
    +a^{m+1}(\mu^{m-1}-1)
  \bigr]
  \;\geq\;0,
\]
since $0<a<1$ and $\mu\geq1$. Hence
\[
  F(m)\;\geq\;F(2)\;=\;r^3\;>\;0
  \qquad\text{for all }m\geq2.
\]
This implies $\Psi(m)\geq0$. Moreover, $a^m\leq(a\mu)^{m-1}$ and
\[
  \phi_m\bigl((a\mu)^{m-1}\bigr)
  \big|_{q=(a\mu)^{m-1}}
  \;=\;
  (a\mu)^{m-1}r^2
  \bigl((a\mu)^{m-1}-(m+1)\bigr)
  \;<\;0.
\]
Since $\phi_m$ is an upward-opening quadratic, it follows that
$\psg^{(m)}(r,(a\mu)^{m-1})\geq a^m$.
By monotonicity in $q$, we conclude that
\[
  c_k=\psg^{(m)}(r,q)
  \;\geq\;a^m
  \;=\;(1-r)^{k-1},
\]
closing the induction.

In the case where $r<0$, the recursion of \Cref{prop: interior iff tilde} satisfies $\tilde r^{(j+1)}_{j+2} = \tilde r^{(j)}_{j+1}/(1+\tilde r^{(j)}_{j+1})$ with $\tilde r^{(0)}_1=r$, which gives $|\tilde r^{(j)}_{j+1}|=|r|/(1-j|r|)$. Hence the sequence $(|\tilde r^{(j)}_{j+1}|)_{0\leq j\leq k-2}$ is increasing, and $$r^*:=\max_j|\tilde r^{(j)}_{j+1}|=|\tilde r^{(k-2)}_{k-1}|=|r|/(1-(k-2)|r|)<1$$ under the range $|r|<1/(k-1)$. The uniform factor in \Cref{prop: ck general} evaluates at $r^*$ to
\[
  \frac{1-r^*}{1+(k-2)r^*}
  \;=\;\frac{\,1-|r|/(1-(k-2)|r|)\,}
             {\,1+(k-2)|r|/(1-(k-2)|r|)\,}
  \;=\;1-(k-1)|r|,
\]
so multiplying $k-1$ factors gives
\[
  c_k\;\geq\;
  \left(\frac{1-r^*}{1+(k-2)r^*}\right)^{k-1}
  \;=\;\bigl(1-(k-1)|r|\bigr)^{k-1}.
\]
\end{proof}

\subsection{Multivariate Reverse Hypercontractivity and Density Sphere Ramsey}
\label{subsec: k function main}

We now state and prove the main analytic result of this section.

\begin{theorem}[Multivariate Reverse Hypercontractivity]
\label{thm: k function reverse hypercontractivity}
Let \(R:=R(r_1,\ldots,r_{k-1})\) be an interior inductive configuration on \((\sn)^k\). For bounded measurable functions $f_1,\ldots,f_k:\sn\to[0,\infty)$ and \(0<p\leq c_R\),
\[
\E_{({X_1},\ldots,{X_k})\sim R}\!\left[\prod_{j=1}^k f_j({X_j})\right] \geq \prod_{j=1}^k \|f_j\|_p - O_R\!\left(\frac{1}{n}\right)\prod_{j=1}^k\|f_j\|_\infty.
\]
\end{theorem}

\begin{proof}
Since each $X_j$ has uniform marginal distribution, we may replace each $f_j$ by a bounded Borel representative taking values in $[0,\|f_j\|_\infty]$. By a standard limiting argument ($f_j\mapsto f_j+\epsilon$, then $\epsilon\downarrow 0$ using dominated convergence), we may assume that each $f_j$ is strictly positive.

It suffices to consider \(n\geq k+1\), since the remaining admissible dimensions can be absorbed by increasing the constant in the error term. We use strong induction on $k$. The base case $k=2$ is covered by \Cref{cor: unified two function base}.

Condition on ${X_1}$ and write ${X_j} = r_1 {X_1} + \sqrt{1-r_1^2}\,{\tilde X_j}$ for $j\geq 2$. By \Cref{prop: interior iff tilde}, the tuple $({\tilde X_2},\ldots,{\tilde X_k})$ is an inductive configuration $R(\tilde r^{(1)}_2,\ldots,\tilde r^{(1)}_{k-1})$ on the equatorial sphere ${X_1}^\perp\cap\sn\cong\mathbb S^{n-2}$. {For a fixed realization $v_1$ of $X_1$, let} $f_j^{v_1}(\hat y):=f_j\bigl(r_1 v_1+\sqrt{1-r_1^2}\,\hat y\bigr)$ denote the slice restriction {for $\hat y\in v_1^\perp\cap\sn$}, so that
\[
  \|f_j^{v_1}\|_q^q \;=\; A_{r_1}(f_j^q)(v_1).
\]

Set $q := c_{k-1}(\tilde r^{(1)}_2,\ldots,\tilde r^{(1)}_{k-1})$. Applying the inductive hypothesis on $\mathbb S^{n-2}$ to $({\tilde X_2},\ldots,{\tilde X_k})$ and the $f_j^{v_1}$ {conditional on $X_1=v_1$}, then averaging over ${X_1}$,
\begin{equation}\label{eq: after inductive hypothesis}
  \E_{({X_1},\ldots,{X_k})\sim R}\!\Bigl[\prod_{j=1}^k f_j({X_j})\Bigr]
  \;\geq\; \E_{{X_1}\sim\sigma}\!\Bigl[f_1({X_1})\prod_{j=2}^k \bigl(A_{r_1}(f_j^q)({X_1})\bigr)^{1/q}\Bigr]
  \;-\; O_R (1/n)\prod_{j=1}^k\|f_j\|_\infty.
\end{equation}
The remaining task is to lower-bound the main term by $\prod_j\|f_j\|_p$ up to an additional $O(1/n)$ error.

First, consider the case $r_1\neq 0$. Set $t_1:=-\log|r_1|$. \Cref{lem: unified Ar Pt proximity} gives
\[
  \bigl\|A_{r_1}(f_j^q)-P_{t_1}\bigl(f_j^q\bigr)^{[r_1]}\bigr\|_2 \;=\; O_{r_1}(1/n)\,\|f_j^q\|_2,
\]
Since $q\leq 1$, the map $u\mapsto u^{1/q}$ is Lipschitz on $[0,\|f_j\|_\infty^q]$ with constant $(1/q)\|f_j\|_\infty^{1-q}$, hence
\[
  \bigl\|(A_{r_1}(f_j^q))^{1/q} - (P_{t_1}\bigl(f_j^q\bigr)^{[r_1]})^{1/q}\bigr\|_2 \;=\; O_R(1/n)\,\|f_j\|_\infty.
\]
For $j\geq2$, write
\[
  {F_j}(v_1):=\bigl(A_{r_1}(f_j^q)(v_1)\bigr)^{1/q},
  \qquad
  {\tilde F_j}(v_1):=\bigl(P_{t_1}\bigl(f_j^q\bigr)^{[r_1]}(v_1)\bigr)^{1/q}.
\]
Since $A_{r_1}$ and $P_{t_1}$ are Markov operators, we have $0\leq {F_j},{\tilde F_j}\leq\|f_j\|_\infty$ almost everywhere. Telescoping the product and applying Cauchy--Schwarz gives
\begin{align*}
  &\left|
    \E_{{X_1}\sim\sigma}\!\left[f_1{(X_1)}\prod_{j=2}^k {F_j}{(X_1)}\right]
    -\E_{{X_1}\sim\sigma}\!\left[f_1{(X_1)}\prod_{j=2}^k {\tilde F_j}{(X_1)}\right]
  \right|
  \\
  &\leq \sum_{j=2}^k
    \E_{{X_1}\sim\sigma}\!\left[
      f_1{(X_1)}|{F_j}{(X_1)}-{\tilde F_j}{(X_1)}|
      \prod_{i=2}^{j-1}{F_i}{(X_1)}
      \prod_{i=j+1}^k {\tilde F_i}{(X_1)}
    \right]
  \\
  &\leq \|f_1\|_2
    \sum_{j=2}^k
    \|{F_j}-{\tilde F_j}\|_2
    \prod_{\substack{i=2\\i\neq j}}^k\|f_i\|_\infty
  \\
  &\leq O_R(1/n)\prod_{j=1}^k\|f_j\|_\infty.
\end{align*}
Writing ${\tilde F}:=\prod_{j\geq2}{\tilde F_j}$, we have reduced to lower-bounding
\[
  \E_{{X_1}\sim\sigma}[f_1{(X_1)} {\tilde F}{(X_1)}]
  =\E_{{X_1}\sim\sigma}\!\Bigl[f_1({X_1})\prod_{j\geq 2} {\tilde F_j}({X_1})\Bigr].
\]

Let $p':=p/(p-1)<0$ be the reverse-H\"older conjugate of $p$. Reverse H\"older inequality~\cite[Theorem~13]{hardy1952inequalities} yields
\[
  \E_{{X_1}\sim\sigma}[f_1{(X_1)} {\tilde F}{(X_1)}] \;\geq\; \|f_1\|_p\,\|{\tilde F}\|_{p'} \;\geq\; \|f_1\|_p\prod_{j\geq 2}\|{\tilde F_j}\|_{(k-1)p'}.
\]
Unfolding ${\tilde F_j}=(P_{t_1}\bigl(f_j^q\bigr)^{[r_1]})^{1/q}$ gives $\|{\tilde F_j}\|_{(k-1)p'}=\|P_{t_1}\bigl(f_j^q\bigr)^{[r_1]}\|_{(k-1)p'/q}^{1/q}$. Because \(r_1\neq0\), \(\phi_{k-1}(q)=q r_1^2(q-k)<0\), whereas \(\phi_{k-1}(0)>0\); hence the smaller root satisfies \(c_R<q\), and therefore \(p/q<1\). Applying \Cref{lem: Pt reverse HC} to $\bigl(f_j^q\bigr)^{[r_1]}$ with source exponent $p/q\in(0,1)$ and target exponent $(k-1)p'/q<0$ at time $t_1$,
\[
  \|P_{t_1}\bigl(f_j^q\bigr)^{[r_1]}\|_{(k-1)p'/q}^{1/q} \;\geq\; \|\bigl(f_j^q\bigr)^{[r_1]}\|_{p/q}^{1/q} \;=\; \|f_j\|_p.
\]
The time hypothesis $t_1\geq\tfrac{1}{2}\log\tfrac{1-(k-1)p'/q}{1-p/q}$ reduces (using $e^{-2t_1}=r_1^2$ and $p'=p/(p-1)$) to the quadratic $\phi_{k-1}(p)\geq 0$ of~\eqref{eq: phi_m definition}, which holds for \(p\leq \psg^{(k-1)}(r_1,q)=c_R\). Chaining the inequalities,
\[
  \E_{{X_1}\sim\sigma}[f_1{(X_1)} {\tilde F}{(X_1)}] \;\geq\; \prod_{j=1}^k\|f_j\|_p,
\]
which wraps up the case $r_1\neq 0$.

For the case where $r_1=0$, the level-$1$ parameters simplify to $\tilde r^{(1)}_i=r_i$, the inductive hypothesis gives \eqref{eq: after inductive hypothesis} with $q:=c_{k-1}(r_2,\ldots,r_{k-1})$; the threshold satisfies \(c_R=q\) in this case. For $j\geq2$, let $F_j(v_1):=(A_0(f_j^q)(v_1))^{1/q}$ and $\tilde F_j{(v_1)}:=\|f_j\|_q=(\E[f_j^q])^{1/q}$ (constant in $v_1$). By \Cref{lem: unified Ar Pt proximity} applied to $h=f_j^q$,
\[
  \|A_0(f_j^q)-\E[f_j^q]\|_2 \;\leq\; O(1/n)\,\|f_j\|_\infty^q,
\]
and the Lipschitz property of $u\mapsto u^{1/q}$ upgrades this to $\|F_j-\tilde F_j\|_2\leq O_R(1/n)\,\|f_j\|_\infty$. Since $0\leq F_j,\tilde F_j\leq\|f_j\|_\infty$ almost everywhere, telescoping the product and applying Cauchy--Schwarz gives
\begin{align*}
  &\left|
    \E_{{X_1}\sim\sigma}\!\left[f_1{(X_1)}\prod_{j=2}^k F_j{(X_1)}\right]
    -\|f_1\|_1\prod_{j=2}^k\|f_j\|_q
  \right|
  \\
  &=\left|
    \E_{{X_1}\sim\sigma}\!\left[
      f_1{(X_1)}\left(\prod_{j=2}^k F_j{(X_1)}-\prod_{j=2}^k\tilde F_j{(X_1)}\right)
    \right]
  \right|
  \\
  &\leq\sum_{j=2}^k
    \E_{{X_1}\sim\sigma}\!\left[
      f_1{(X_1)}|F_j{(X_1)}-\tilde F_j{(X_1)}|
      \prod_{i=2}^{j-1}F_i{(X_1)}
      \prod_{i=j+1}^k\tilde F_i{(X_1)}
    \right]
  \\
  &\leq\|f_1\|_2
    \sum_{j=2}^k
    \|F_j-\tilde F_j\|_2
    \prod_{\substack{i=2\\i\neq j}}^k\|f_i\|_\infty
  \\
  &\leq O_R(1/n)\prod_{j=1}^k\|f_j\|_\infty.
\end{align*}
Consequently,
\begin{align*}
  \E_{{X_1}\sim\sigma}\!\left[f_1{(X_1)}\prod_{j=2}^k F_j{(X_1)}\right]
  &\geq \|f_1\|_1\prod_{j=2}^k\|f_j\|_q
    -O_R(1/n)\prod_{j=1}^k\|f_j\|_\infty
  \\
  &\geq \prod_{j=1}^k\|f_j\|_p
    -O_R(1/n)\prod_{j=1}^k\|f_j\|_\infty,
\end{align*}
where the last inequality follows from the monotonicity of $L^p$ means, since $p\leq q\leq1$.
\end{proof}

Specializing the theorem to indicator functions $f_j=\indicator_{A_j}$ gives $\|f_j\|_\infty\leq1$ and $\prod_j\|f_j\|_p=\prod_j\sigma(A_j)^{1/p}$. This yields the multivariate density sphere Ramsey result below.

\begin{corollary}[Multivariate Density Sphere Ramsey]
\label{cor: density sphere ramsey multiple set}
Let $R:=R(r_1,\ldots,r_{k-1})$ be an interior inductive configuration on $(\sn)^k$, and let $A_1,\ldots,A_k\subseteq\sn$ be measurable sets. For any $0<p\leq c_R$,
\[
\Pr_{({X_1},\ldots,{X_k})\sim R}[{X_j}\in A_j\ \forall\, j]
\geq \prod_{j=1}^k \sigma(A_j)^{1/p}
- O_R\!\left(\frac{1}{n}\right).
\]
In particular, if there is some $\alpha>0$ such that ${\sigma(A_j)} \geq \alpha > 0$ for all $j$, this probability is positive for all sufficiently large $n$.
\end{corollary}

\section{Robust hardness for folded idempotent promise CSPs}
\label{sec: fipcsp}

The preceding section established a multivariate density sphere Ramsey theorem for interior inductive configurations, allowing different vertices $(X_1,\ldots,X_k)$ to lie in different measurable sets $A_1,\ldots,A_k$ of constant positive density. Building on the sphere-coloring framework of Brakensiek, Guruswami, and Sandeep~\cite{brakensiek2023sdps}, we use this theorem to construct finite integrality gap instances for the basic semidefinite programming (SDP) relaxation of Boolean promise CSPs whose strong predicates satisfy a \emph{balanced interior inductive condition} (\Cref{def: inductive predicate}). Applying Raghavendra's reduction~\cite{raghavendra2008optimal}, as extended to this setting by Brakensiek, Guruswami, and Sandeep, these integrality gap instances imply Unique Games hardness of robust approximation for the corresponding Boolean promise CSPs.

\subsection{Folded Idempotent Promise CSPs}
\label{subsec: fipcsp def}

We begin by defining Boolean constraint satisfaction problems (CSPs).

\begin{definition}[Constraint Satisfaction Problem]
Let $P\subseteq \{-1,+1\}^k$ be a predicate of arity $k$. An \emph{instance} $\Phi=(V,\Constraints)$ of the constraint satisfaction problem (CSP) associated with the predicate $P$ (i.e. ``$\Phi$ is an instance of $\CSP(P)$"), consists of a variable set $V=\{u_1,u_2,\ldots,u_n\}$ and a constraint set $\Constraints=(C_1,C_2,\ldots,C_m)$, where each constraint $C_i\in V^k$ consists of a tuple of variables $C_i=(u_{i,1},u_{i,2},\ldots,u_{i,k})$. For an assignment $\psi:V\to\{-1,+1\}$ and a constraint $C=(x_1,\ldots,x_k)$, write $\psi(C):=(\psi(x_1),\ldots,\psi(x_k))$. The assignment satisfies $C_i$ if $\psi(C_i)\in P$. In the decision version of $\CSP(P)$, the objective is to decide if there is an assignment to a given instance of $\CSP(P)$ that satisfies all constraints. In the search version, the objective is to find such an assignment to a given instance of $\CSP(P)$ when it exists.
\end{definition}

Promise CSP is a generalization of CSP which was formally introduced in \cite{austrin20172+varepsilon}, and its systematic study was undertaken in \cite{brakensiek2021promise,barto2021algebraic} (see also the survey~\cite{krokhin2022invitation}). A \emph{promise CSP} $\PCSP(P,Q)$ generalizes CSP by specifying a pair of predicates $P\subseteq Q\subseteq \{-1,+1\}^k$, where we call $P$ the \emph{strong predicate} and $Q$ the \emph{weak predicate}. An assignment $\psi:V\to \{-1,+1\}$ is said to strongly satisfy the constraint $C_i$ if $\psi(C_i)\in P$, and $\psi$ is said to weakly satisfy the constraint $C_i$ if $\psi(C_i)\in Q$. In the decision version of $\PCSP(P,Q)$, given an input instance $\Phi=(V,\Constraints)$ of $\PCSP(P,Q)$, the objective is to distinguish between the two cases:
\begin{itemize}
    \item There is an assignment $\psi_1:V\rightarrow {\{-1,+1\}}$ that strongly satisfies all the constraints.
    \item There is no assignment $\psi_2:V\rightarrow{\{-1,+1\}}$ that weakly satisfies all the constraints.
\end{itemize}
In the search version of $\PCSP(P,Q)$, given an input instance $\Phi=(V,\Constraints)$ of $\PCSP(P,Q)$ with the promise that there is an assignment $\psi_1:V\rightarrow {\{-1,+1\}}$ that strongly satisfies all the constraints, the objective is to find an assignment $\psi_2:V\rightarrow{\{-1,+1\}}$ that weakly satisfies all the constraints.

Following~\cite{brakensiek2023sdps}, we consider a different notion of a PCSP instance which incorporates variable folding, i.e. the negation of variables, and allows for the setting of constants, which we call idempotence.

\begin{definition}[Folded Idempotent Promise CSP]
\label{def: fipcsp}
Given predicates $P\subseteq Q\subseteq \{-1,+1\}^k$ of arity $k$, an instance $\Phi=(V,\Constraints)$ of $\fiPCSP(P,Q)$ consists of a variable set $V=\{u_1,u_2,\ldots,u_n\}$ and a constraint set $\Constraints=(C_1,C_2,\ldots,C_m)$. Each variable $u_j$ has two corresponding literals: the positive literal $u_j$ and the negative literal $\overline{u_j}$. We also have two constant literals corresponding to the elements of $\{-1,+1\}$. Each constraint $C_i$ consists of a tuple of $k$ literals
$$C_i=(x_{i,1},x_{i,2},\ldots,x_{i,k})\in {\left(V\cup\overline{V}\cup\{-1,+1\}\right)^k},
\qquad\overline{V}:=\{\overline u:u\in V\}.$$

An assignment \(\psi:V\to\{-1,+1\}\) extends to literals by \(\psi(\overline u):=-\psi(u)\) for every $u\in V$ and \(\psi(b):=b\) for \(b\in\{-1,+1\}\). Given an instance $\Phi=(V,\Constraints)$ of $\fiPCSP(P,Q)$, the assignment $\psi$ is said to strongly (and respectively weakly) satisfy the constraint $C_i$ if $\psi(C_i)\in P$ (and respectively ${\psi(C_i)\in Q}$). The corresponding optimum fractions of satisfiable constraints in $\Phi$ are denoted by

\[
  \begin{aligned}
  \val_P(\Phi):=\max_\psi\frac{|\{C\in\Constraints:\psi(C)\in P\}|}{|\Constraints|},\qquad
  \val_Q(\Phi):=\max_\psi\frac{|\{C\in\Constraints:\psi(C)\in Q\}|}{|\Constraints|}\\[3pt]
  \end{aligned}
\]
which are referred to as the strong value and weak value of $\Phi$, respectively.
\end{definition}

Robustness in the context of promise CSPs asks whether strong value tending to one implies that one can efficiently find an assignment with weak value tending to one~\cite{zwick1998finding,brakensiek2023sdps}. We define below the gap-decision version, which is computationally weaker than the corresponding search version and thus allows us to establish stronger hardness results.

\begin{definition}[Robust Approximation]
\label{def: robust algorithm}
Let \(g:[0,1]\to[0,1]\) be nondecreasing with $g(x) \ge x$ for all $x$. An algorithm for \(\fiPCSP(P, Q)\) is \(g\)-robust if given \(\epsilon\in[0,1]\) and an instance \(\Phi\) of \(\fiPCSP(P, Q)\), it can distinguish between the two cases:
\begin{itemize}
  \item There is an assignment that strongly satisfies at least \(1-\epsilon\) of the constraints.
  \item There is no assignment that weakly satisfies at least \(1-g(\epsilon)\) of the constraints.
\end{itemize}
We say that \(\fiPCSP(P, Q)\) admits a \emph{robust approximation} if it admits a polynomial-time \(g\)-robust algorithm for some nondecreasing \(g\) satisfying \(\lim_{\epsilon\downarrow0}g(\epsilon)=0\).
\end{definition}

\subsection{The Basic SDP}
The basic semidefinite programming (SDP) relaxation is a natural way to approximate CSP optimization above. We now describe the basic SDP relaxation of an instance of an $\fiPCSP$, similar to how it is presented in~\cite[Section~2.2]{brakensiek2023sdps}.

\begin{definition}[Basic SDP Relaxation]
\label{def: basic sdp}
Given predicates $P\subseteq Q\subseteq \{-1,+1\}^k$ of arity $k$, let $\Phi=(V,\Constraints)$ be an instance of $\fiPCSP(P,Q)$. For each variable $u\in V$, we associate a vector $v_u$, together with a common truth vector $v_0$, all in $\R^{|V|+1}$. We extend the vector assignment to all literals by defining the map $v:V\cup\overline V\cup\{-1,+1\}\to\R^{|V|+1}$ as
\[
  v(x):=
  \begin{cases}
    v_u, & x=u\in V,\\
    -v_u, & x=\overline u\in\overline V,\\
    b v_0, & x=b\in\{-1,+1\}.
  \end{cases}
\]
Since a constraint $C=(x_1,\ldots,x_k)\in\Constraints$ may contain repeated variables, let $S_C\subseteq V$ denote the set of underlying variables appearing in $C$, and let
\[
  \mathcal A_C:=\{\tau:S_C\to\{-1,+1\}\}
\]
denote the set of \emph{local Boolean assignments} to these variables. For $\tau\in\mathcal A_C$, extend $\tau$ to literals as in \Cref{def: fipcsp} and write
\[
  \tau(C):=(\tau(x_1),\ldots,\tau(x_k)).
\]
For each constraint $C$, we introduce a probability distribution $\lambda_C$ on $\mathcal A_C$, called the \emph{local SDP distribution}, and define the \emph{local SDP error} by
\[
  \epsilon_C:=\Pr_{\tau\sim\lambda_C}[\tau(C)\notin P],
\]
representing the probability that a local Boolean assignment $\tau\sim\lambda_C$ does not satisfy the strong predicate $P$.

The basic SDP relaxation is given by
\[
\begin{aligned}
  \text{maximize:}\quad
    &1-\frac{1}{|\Constraints|}\sum_{C\in\Constraints}\epsilon_C \\
  \text{subject to:}\quad
  \epsilon_C
    &\geq 0,
    && C\in\Constraints,
    \\
  \lambda_C(\tau)
    &\geq 0,
    && C\in\Constraints,\ \tau\in\mathcal A_C,
    \\
  \sum_{\tau\in\mathcal A_C}\lambda_C(\tau)
    &=1,
    && C\in\Constraints,
    \\
  \sum_{\substack{\tau\in\mathcal A_C\\\tau(C)\in P}}
    \lambda_C(\tau)
    &=1-\epsilon_C,
    && C\in\Constraints,
    \\
  \langle v_0,v_0\rangle
    &=1,
    \\
  \langle v_u,v_u\rangle
    &=1,
    && u\in V,
    \\
\text{(First moments)}\qquad  \langle v(x_i),v_0\rangle
    &=\sum_{\tau \in\mathcal A_C}
      \lambda_C(\tau)\tau(x_i),
    && C\in\Constraints,\ i\in[k],
    \\
\text{(Second moments)}\qquad  \langle v(x_i),v(x_j)\rangle
    &=\sum_{\tau\in\mathcal A_C}
      \lambda_C(\tau)\tau(x_i)\tau(x_j),
    && C\in\Constraints,\ i,j\in[k].
\end{aligned}
\]

We define the \emph{basic SDP value} of $\Phi$ to be the optimal value of the above maximization problem, or equivalently,
\[
  \begin{aligned}
  \sdpval(\Phi):=\max_{\text{feasible SDP solutions}}\frac{1}{|\Constraints|}
  \sum_{C\in\Constraints}\Pr_{\tau\sim\lambda_C}[\tau(C)\in P].\\[3pt]
  \end{aligned}
\]
\end{definition}

When considering a fixed constraint $C=(x_1,\ldots,x_k)$, we write $v_i:=v(x_i)$ for the vector associated with its $i$th literal. Sampling a local Boolean assignment $\tau\sim\lambda_C$ induces a distribution $\lambda$ on $\{-1,+1\}^k$ through the tuple $a:=\tau(C)=(\tau(x_1),\ldots,\tau(x_k))$. We call $\lambda$ the \emph{induced coordinate distribution}. In this notation, the first and second moment constraints become
\[
  \langle v_i,v_0\rangle=\E_{a\sim\lambda}[a_i],
  \qquad
  \langle v_i,v_j\rangle=\E_{a\sim\lambda}[a_i a_j]
  \quad(i,j\in[k]),
\]
and the local SDP error is $\epsilon_C=\Pr_{a\sim\lambda}[a\notin P]$. Thus, the local SDP solution for each constraint can be viewed as a geometric configuration of $k$ unit vectors whose inner products encode the first and second moments of its induced coordinate distribution.

Every Boolean assignment \(\psi\) of $\Phi$ gives a feasible SDP solution by setting \(v_u:=\psi(u)v_0\) and taking \(\lambda_C\) to be the point mass at \(\psi|_{S_C}\). Therefore
\[
  \val_P(\Phi)
  \leq
  \sdpval(\Phi)
  \leq1.
\]

If there is an assignment \(\psi\) that strongly satisfies all the constraints of $\Phi$, then the basic SDP relaxation of $\Phi$ is feasible with error $0$, equivalently $\sdpval(\Phi)=1$. A basic SDP solution of value one has zero local error on every constraint, so the coordinate distribution induced by each $\lambda_C$ is supported on the strong predicate $P$. Nevertheless, the existence of such local SDP distributions and consistent vectors need not imply that there is a Boolean assignment \(\psi\) satisfying all the weak constraints. This discrepancy is the source of SDP integrality gaps.

Raghavendra~\cite{raghavendra2008optimal} established a general reduction from integrality gaps for the basic SDP relaxation of CSPs to Unique Games Conjecture (UGC)~\cite{khot2002power} based inapproximability results. As observed by Brakensiek, Guruswami, and Sandeep~\cite{brakensiek2023sdps}, this reduction is verbatim applicable to $\fiPCSP$s. We say that a problem is \emph{UG-hard} if the gap version of Unique Games appearing in UGC admits a polynomial-time reduction to it. In particular, assuming UGC, no polynomial-time algorithm solves a UG-hard problem unless $\mathsf{P}=\mathsf{NP}$.

\begin{theorem}[\cite{raghavendra2008optimal,brakensiek2023sdps}]
\label{thm: raghavendra gap reduction}
Let $P\subseteq Q\subseteq\{-1,+1\}^k$ be predicates of arity $k$. Suppose there is a finite instance ${\Phi_{\mathrm{gap}}}$ of $\fiPCSP(P,Q)$ such that
\[
  \sdpval({\Phi_{\mathrm{gap}}})\geq c,\qquad \val_Q({\Phi_{\mathrm{gap}}})\leq s.
\]
Then, for every constant $\epsilon>0$ satisfying $c-\epsilon>s+\epsilon$, it is UG-hard to distinguish between the following two cases for an instance $\Phi$ of $\fiPCSP(P,Q)$:
\begin{itemize}
  \item (Completeness) There exists an assignment that strongly satisfies at least a $c-\epsilon$ fraction of the constraints, i.e.,
    \[
      \val_P(\Phi)\geq c-\epsilon.
    \]
  \item (Soundness) Every assignment weakly satisfies at most an $s+\epsilon$ fraction of the constraints, i.e.,
    \[
      \val_Q(\Phi)\leq s+\epsilon.
    \]
\end{itemize}
\end{theorem}

In other words, given a finite basic SDP integrality gap, Raghavendra's reduction transforms a Unique Games instance into an instance of $\fiPCSP(P,Q)$ whose strong value in the completeness case is arbitrarily close to the SDP value of the gap instance, and whose weak value in the soundness case is at most the weak value of the gap instance plus an arbitrarily small additive error.

The following corollary establishes that, to show robust approximation of $\fiPCSP(P,Q)$ is UG-hard, it suffices to construct a family of integrality gap instances whose basic SDP values approach 1 while their weak values remain bounded away from 1.

\begin{corollary}[Basic SDP Gaps Imply Robust UG-Hardness]
\label{thm: hardness reduction}
Given predicates $P\subseteq Q\subseteq\{-1,+1\}^k$ of arity $k$, suppose that there is a constant $\delta>0$ such that, for every $0<\epsilon<1/2$, there is a finite instance $\Phi_\epsilon$ of $\fiPCSP(P,Q)$ with
\[
  \sdpval(\Phi_\epsilon)\geq1-\epsilon,
  \qquad
  \val_Q(\Phi_\epsilon)\leq1-\delta.
\]
Then, for every constant $0<\xi<\delta/2$, given an instance ${\Phi}$ of $\fiPCSP(P,Q)$, it is UG-hard to distinguish the cases:
\begin{itemize}
    \item (Completeness) $\val_P({\Phi})\geq1-\xi$.
    \item (Soundness) $\val_Q({\Phi})\leq1-\frac{\delta}{2}$.
\end{itemize}
Consequently, robust approximation for $\fiPCSP(P,Q)$ is UG-hard.
\end{corollary}

\begin{proof}
Fix $0<\xi<\delta/2$ and set $\epsilon:=\xi/2$. Apply \Cref{thm: raghavendra gap reduction} to the integrality gap instance $\Phi_\epsilon$ with $c=1-\epsilon$, $s=1-\delta$, and $\epsilon$. For any instance ${\Phi}$ of $\fiPCSP(P,Q)$, it is UG-hard to distinguish between
\begin{align*}
  \text{Completeness:}\qquad
  \val_P({\Phi})
  &\geq 1-2\epsilon
  =1-\xi,\\
  \text{Soundness:}\qquad
  \val_Q({\Phi})
  &\leq 1-\delta+\epsilon
  <1-\frac{\delta}{2}.
\end{align*}

Now suppose that $\fiPCSP(P,Q)$ admits a polynomial-time $g$-robust approximation algorithm for some nondecreasing function $g$ with $\lim_{\epsilon\downarrow0}g(\epsilon)=0$. Choosing a sufficiently small constant $0<\xi<\delta/2$ such that $g(\xi)<\delta/2$, the algorithm would distinguish the above completeness and soundness cases, contradicting the Unique Games Conjecture.
\end{proof}

Thus, using the corollary above, showing UG-hardness of robust approximation of $\fiPCSP(P,Q)$ reduces to constructing basic SDP gaps.

\subsection{From Multivariate Density Sphere Ramsey to SDP Integrality Gaps}
\label{subsec: inductive predicate}
Recall that in the basic SDP relaxation, each constraint $C=(x_1,\ldots,x_k)$ is associated with unit vectors $v_i=v(x_i)$ whose pairwise inner products are determined by the second moments of the induced coordinate distribution $\lambda$:
\[
  \langle v_i,v_j\rangle=\E_{a\sim\lambda}[a_i a_j]
  \qquad(i,j\in[k]).
\]
Thus, $(v_1,\ldots,v_k)$ forms a spherical configuration. When $P$ admits a \emph{balanced interior inductive} witness, we can choose a zero-error local SDP distribution whose associated spherical configuration $(v_1,\ldots,v_k)$ is interior inductive, allowing us to apply the multivariate density sphere Ramsey theorem from \Cref{sec: multivariate RHC} to construct SDP integrality gaps.

Specifically, we show that for every \emph{balanced interior inductive predicate} (\Cref{def: inductive predicate}) $P$ and every weak predicate $Q$ with $P\subseteq Q\subsetneq\{-1,+1\}^k$, there exists a constant $\delta>0$ such that, for every $\epsilon>0$, we can construct an instance $\Phi_\epsilon$ of $\fiPCSP(P,Q)$ admitting a feasible basic SDP solution with average error at most $\epsilon$, while every Boolean assignment violates at least a $\delta$ fraction of the constraints under $Q$. In other words,
\[
  \sdpval(\Phi_\epsilon)\geq 1-\epsilon,
  \qquad
  \val_Q(\Phi_\epsilon)\leq 1-\delta.
\]

\subsection{From the Basic SDP to Sphere Colorings}

For \(P\subseteq\{-1,+1\}^k\), let \(\Delta(P)\) denote the set of probability distributions supported on \(P\). Recall that a zero-error local SDP solution yields unit vectors $(v_1,\ldots,v_k)$ whose inner products encode the first and second moments of a distribution supported on $P$. We call such spherical configurations $P$-configurations.

\begin{definition}[$P$-Configuration]
\label{def: p configuration}
Let $P\subseteq\{-1,+1\}^k$ and fix a unit truth vector $v_0\in\sn$. A tuple of unit vectors $(v_1,\ldots,v_k)\in(\sn)^k$ is called a \emph{$P$-configuration} with respect to $v_0$ if there exists a witness distribution $\lambda\in\Delta(P)$ satisfying
\[
  \langle v_i,v_0\rangle=\E_{a\sim\lambda}[a_i],
  \qquad
  \langle v_i,v_j\rangle=\E_{a\sim\lambda}[a_i a_j]
  \quad(i,j\in[k]).
\]
\end{definition}

Conversely, every $P$-configuration can be realized as the literal vectors of a zero-error local SDP solution by using its witness distribution $\lambda$. For any $P$-configuration with witness distribution $\lambda\in\Delta(P)$, the first-moment constraints imply that for $b\in\{-1,+1\}$,
\[
  v_i=bv_0
  \implies \E_{a\sim\lambda}[a_i]=b
  \implies \Pr_{a\sim\lambda}[a_i=b]=1.
\]

Similarly, the second-moment constraints imply that for $b\in\{-1,+1\}$,
\[
  v_i=bv_j
  \implies \E_{a\sim\lambda}[a_i a_j]=b
  \implies \Pr_{a\sim\lambda}[a_i=ba_j]=1.
\]
Thus, we may identify identical vectors with the same variable, antipodal vectors with negations of the same variable, and the vectors $\pm v_0$ with the constants $\pm1$. Under this identification, a $P$-configuration $(v_1,\ldots,v_k)$ determines a constraint $C=(x_1,\ldots,x_k)$, where $x_i$ is the literal or constant associated with $v_i$. Sampling $a\sim\lambda$ almost surely determines a unique local Boolean assignment $\tau\in\mathcal A_C$ satisfying $\tau(C)=a$. Hence the witness distribution $\lambda$ induces a valid local SDP distribution $\lambda_C$ for $C$.

Given a feasible basic SDP solution with vector assignment $v$, a natural approach to obtaining a Boolean assignment is to use a rounding map $f:\sn\to\{-1,+1\}$ and set the Boolean assignment $\psi(u):=f(v(u))$ for every variable $u\in V$. Recall that the SDP vector assignment satisfies $v(\overline u)=-v(u)$ and $v(b)=bv_0$ for $b\in\{-1,+1\}$. To ensure that the resulting Boolean assignment is consistent with negated variables and constants, we require
\[
  f(-x)=-f(x),
  \qquad
  f(v_0)=+1.
\]
These conditions motivate the following definition.

\begin{definition}[Folded and Idempotent Maps]
\label{def: folded idempotent map}
Fix a unit truth vector $v_0\in\sn$. A map $f:\sn\to\{-1,+1\}$ is \emph{folded} if
\[
  f(-x)=-f(x)\qquad(x\in\sn),
\]
and a map is \emph{idempotent} with respect to $v_0$ if $f(v_0)=+1$.
\end{definition}

In particular, a folded idempotent map satisfies
\[
  f(v(\overline u))=-f(v(u)),
  \qquad
  f(v(b))=b\quad(b\in\{-1,+1\}),
\]
and hence the assignment $\psi(x)=f(v(x))$ is consistent with the interpretation of negated variables and constants.

Foldedness and idempotence ensure that rounding produces a consistent Boolean assignment, but do not guarantee weak satisfaction of the constraints. Since the literal vectors of every zero-error local SDP constraint form a $P$-configuration, we require the rounding map to send every $P$-configuration to a tuple in $Q$. This motivates the following definition.

\begin{definition}[Respecting $(P,Q)$]
\label{def: respecting pcsp}
A folded idempotent map $f:\sn\to\{-1,+1\}$ \emph{respects} $(P,Q)$ with respect to $v_0$ if every $P$-configuration $(v_1,\ldots,v_k)$ with respect to $v_0$ satisfies
\[
  (f(v_1),\ldots,f(v_k))\in Q.
\]
\end{definition}

If a folded idempotent map respects $(P,Q)$, then applying it to round a basic SDP solution of value one yields a Boolean assignment that weakly satisfies every constraint. The more important direction is the converse: does the absence of such a rounding map imply a basic SDP integrality gap? Brakensiek, Guruswami, and Sandeep~\cite{brakensiek2023sdps} answer this question affirmatively, establishing the equivalence stated in the following lemma.

\begin{lemma}[\cite{brakensiek2023sdps}, Corollary~5.7]
\label{lem: bgs coloring gap}
Let $P\subseteq Q\subseteq\{-1,+1\}^k$ be predicates of arity $k$. There exists a finite instance $\Phi$ of $\fiPCSP(P,Q)$ with
\[
  \sdpval(\Phi)=1,
  \qquad
  \val_Q(\Phi)<1
\]
if and only if, for some positive integer $n$ and a fixed truth vector $v_0\in\sn$, there exists no folded idempotent map $f:\sn\to\{-1,+1\}$ that respects $(P,Q)$ with respect to $v_0$.
\end{lemma}

Combining \Cref{lem: bgs coloring gap} with \Cref{thm: hardness reduction}, to establish robust UG-hardness of $\fiPCSP(P,Q)$, it suffices to show that, in some dimension, there exists no folded idempotent coloring that respects $(P,Q)$. Brakensiek, Guruswami, and Sandeep~\cite[Theorem~1.4]{brakensiek2023sdps} used this approach to establish robust UG-hardness for pairs of symmetric Boolean predicates that lack both majority (MAJ) and alternating threshold (AT) polymorphisms of odd arities. In particular, they reduced the problem to a small collection of predicate pairs and used results from sphere Ramsey theory to rule out the existence of sphere coloring rounding maps $f:\sn\rightarrow\{-1,+1\}$ respecting these pairs, thereby establishing basic SDP integrality gaps with perfect completeness.

We follow a similar approach for a different class of predicates, which we call \emph{balanced interior inductive predicates} (\Cref{def: inductive predicate}). For such a strong predicate $P$ and any weak predicate $Q$ satisfying $P\subseteq Q\subsetneq\{-1,+1\}^k$, we use the multivariate density sphere Ramsey theorem developed in \Cref{sec: multivariate RHC} to rule out the existence of measurable folded idempotent colorings that respect $(P,Q)$.

There is, however, a technical obstacle to applying \Cref{lem: bgs coloring gap} directly: it requires ruling out all folded idempotent colorings, whereas our multivariate density sphere Ramsey theorem applies only to measurable colorings. We overcome this obstacle by discretizing the sphere and rounding the vectors of spherical configurations. Unlike the integrality gap construction of BGS, which achieves a basic SDP value of 1, our construction achieves a basic SDP value arbitrarily close to 1 while keeping the weak value bounded away from 1 by a constant. By \Cref{thm: hardness reduction}, such integrality gaps are sufficient to establish robust UG-hardness.

For a permutation \(\pi\) of \([k]\), write
\[
  \pi P
  :=\bigl\{(a_{\pi(1)},\ldots,a_{\pi(k)}):a\in P\bigr\}.
\]
Simultaneously replacing predicates \((P,Q)\) by \((\pi P,\pi Q)\) merely reorders the positions in every constraint and therefore gives an equivalent promise CSP problem. We therefore suppress the coordinate ordering from the notation once it is fixed. To describe the class of predicates to which we will apply our multivariate density sphere Ramsey theorem, we first introduce balanced distributions and their second-moment matrices.

\begin{definition}
\label{def: balanced distribution}
Let $\lambda$ be a probability distribution on $\{-1,+1\}^k$. The distribution $\lambda$ is \emph{balanced} if $\E_{a\sim\lambda}[a_i]=0$ for every $i\in[k]$. Its second-moment matrix $G^\lambda$ is defined by
\[
    G^\lambda:=\E_{a\sim\lambda}[aa^\top],
    \qquad
    G^\lambda_{ij}=\E_{a\sim\lambda}[a_i a_j]
    \quad(i,j\in[k]).
\]
Note that $G^\lambda$ is positive semidefinite and has unit diagonal. 
\end{definition}

\begin{definition}[Balanced Inductive Predicate]
\label{def: inductive predicate}
Let $P\subseteq\{-1,+1\}^k$ be a predicate. A coordinate ordering together with a distribution $\lambda\in\Delta(P)$ is a \emph{balanced inductive witness} for $P$ if $\lambda$ is balanced and its second-moment matrix $G^\lambda$, with respect to the chosen coordinate ordering, is a staircase matrix as in \Cref{def: inductive configuration}.

A balanced inductive witness is \emph{interior} if $G^\lambda\succ0$ and \emph{boundary} if $G^\lambda$ is singular.

We call $P$ \emph{balanced interior inductive} if it admits an interior witness, \emph{balanced boundary inductive} if it admits a boundary witness but no interior witness, and \emph{non-inductive} if it admits no balanced inductive witness.
\end{definition}

Suppose that $P$ is balanced interior inductive and fix an interior witness $\lambda\in\Delta(P)$. By balancedness and the first-moment constraints,
\[
  \langle v_i,v_0\rangle=\E_{a\sim\lambda}[a_i]=0
  \qquad(i\in[k]),
\]
so the vectors $v_1,\ldots,v_k$ of a $P$-configuration witnessed by $\lambda$ lie on the equatorial sphere $v_0^\perp\cap\sn\cong\mathbb S^{n-2}$. Moreover, since $G^\lambda$ is a positive definite staircase matrix, these vectors form an interior inductive configuration on this equatorial sphere. The restriction of any folded idempotent map to the equatorial sphere remains folded. If this restriction is measurable with respect to the uniform measure on the equatorial sphere, then its two color classes $f^{-1}(-1)$ and $f^{-1}(+1)$ have measure $1/2$ on the equatorial sphere. This allows us to apply our multivariate density sphere Ramsey theorem to $(v_1,\ldots,v_k)$ on the equatorial sphere $\mathbb S^{n-2}$.

\subsection{Basic SDP Gap Construction}

We first establish a quantitative lower bound on the occurrence of prescribed color patterns in interior inductive configurations, which will be used to bound the weak value of our constructed instances away from one. For notational convenience, we work directly on $\sn$, which will serve as the equatorial sphere in the SDP construction.

\begin{theorem}[Uniform Density of Prescribed Patterns]
\label{thm: all patterns appear}
For $n\geq k$, let $R=R(r_1,\ldots,r_{k-1})$ be an interior inductive configuration on $\sn$. Then, for any measurable folded maps \(f_1,\ldots,f_k:\sn\to\{-1,+1\}\) and any pattern \(a=(a_1,\ldots,a_k)\in\{-1,+1\}^k\),
\[
  \Pr_{(X_1,\ldots,X_k)\sim R}
  \bigl[f_i({X_i})=a_i\ \forall i\in[k]\bigr]
  \geq
  2^{-k/c_R}
  -O_R\!\left(\frac{1}{n}\right).
\]
In particular, for all sufficiently large \(n\), this probability is at least \(2^{-k/c_R-1}\).
\end{theorem}

\begin{proof}
Set \(A_i:=f_i^{-1}(a_i)\). Antipodal invariance of \(\sn\) and foldedness give \(\sigma(A_i)=1/2\). Applying \Cref{cor: density sphere ramsey multiple set} with \(p=c_R\) on $\sn$ gives
\[
  \Pr_{(X_1,\ldots,X_k)\sim R}[X_i\in A_i\ \forall i]
  \geq
  \prod_{i=1}^k(1/2)^{1/c_R}
  -O_R\!\left(\frac{1}{n}\right)
  =
  2^{-k/c_R}-O_R\!\left(\frac{1}{n}\right) \ . \qedhere
\]
\end{proof}

We now follow the construction of Brakensiek, Guruswami, and Sandeep~\cite[Lemma~5.6]{brakensiek2023sdps}, with the additional steps of discretizing the sphere and rounding the configuration vectors to overcome the measurability issue discussed above. We construct finite instances whose basic SDP values are arbitrarily close to one while their weak values remain bounded away from one.

\begin{theorem}[Robust UG-Hardness for Balanced Interior Inductive Predicates]
\label{thm: no robust algo from interior R}
Let $P\subseteq Q\subsetneq\{-1,+1\}^k$ be predicates of arity $k$. If \(P\) is balanced interior inductive, then there is a constant \(\delta=\delta(P)>0\) such that, for every \(0<\epsilon<1/2\), some finite instance \(\Phi_\epsilon\) satisfies
\[
  \sdpval(\Phi_\epsilon)\geq1-\epsilon,
  \qquad
  \val_Q(\Phi_\epsilon)\leq1-\delta.
\]
Consequently, robust approximation for $\fiPCSP(P, Q)$ is UG-hard.
\end{theorem}

\begin{proof}
In this proof, we also allow weighted $\fiPCSP$ instances $\Phi=(V,\Constraints,w)$, where each constraint $C$ has weight $w_C\geq0$ and $\sum_{C\in\Constraints}w_C=1$. The weak value is
$$\val_Q(\Phi):=\max_\psi\sum_{C\in\Constraints:\psi(C)\in Q}w_C,$$
and their SDP value is
$$\sdpval(\Phi):=1-\min_{\text{feasible SDP solutions}}\sum_{C\in\Constraints}w_C\epsilon_C.$$
Equal weights $w_C=1/|\Constraints|$ recover the unweighted case.

Fix a balanced interior inductive witness $\lambda\in\Delta(P)$ and a coordinate ordering such that $G^\lambda=G(r_1,\ldots,r_{k-1})\succ0$. Let $R:=R(r_1,\ldots,r_{k-1})$ be the associated interior inductive configuration, with threshold $c_R>0$.

Choose $a^\star\notin Q$. By \Cref{thm: all patterns appear}, we may fix a sufficiently large dimension such that, for every $k$-tuple of measurable folded maps $f_1,\ldots, f_k$,
\[
  \Pr_{({X_1},\ldots,{X_k})\sim R}
  \bigl[f_i({X_i})=a_i^\star\ \forall i\bigr]
  \geq 2\delta,
  \qquad
  \delta:=2^{-k/c_R-2}>0.
\]

Fix $0<\epsilon<1/2$ and set $\eta:=\epsilon/\left(4\binom{k}{2}\right)$. We first construct a weighted instance $\Phi$ of $\fiPCSP(P,Q)$ with $\sdpval(\Phi)\geq1-\epsilon$ and $\val_Q(\Phi)\leq1-2\delta$, and then convert it into an unweighted instance.

Let $F\subseteq\sn$ consist of the points whose first nonzero coordinate is positive, so that $F$ is measurable and $\sn=F\sqcup(-F)$. Partition $F$ into finitely many nonempty measurable sets $B_1^+,\ldots,B_M^+$ of diameter at most $\eta$. Setting $B_t^-:=-B_t^+$, we obtain
\[
  \sn=\bigsqcup_{t=1}^M(B_t^+\sqcup B_t^-),
  \qquad
  \diam(B_t^\pm)\leq\eta.
\]
Choose a representative $z_t\in B_t^+$ for each $t\in[M]$. For a variable $u$ and a sign $b\in\{-1,+1\}$, write
\[
  b\cdot u:=
  \begin{cases}
    u, & b=+1,\\
    \overline u, & b=-1.
  \end{cases}
\]

We construct a $k$-partite weighted instance $\Phi=(V,\Constraints,w)$ as follows. For each $\mathbf t=(t_1,\ldots,t_k)\in[M]^k$ and $\mathbf b=(b_1,\ldots,b_k)\in\{-1,+1\}^k$, define
\[
\begin{aligned}
  \text{Variable set:}\qquad
  V
  &:=\{u_{i,t}:i\in[k],\ t\in[M]\},\\
  \text{Constraints:}\qquad
  C_{\mathbf t,\mathbf b}
  &:=(b_1\cdot u_{1,t_1},\ldots,b_k\cdot u_{k,t_k}),\\
  \text{Constraint weights:}\qquad
  w_{\mathbf t,\mathbf b}
  &:=\Pr_{(X_1,\ldots,X_k)\sim R}
  \bigl[X_i\in B_{t_i}^{b_i}\ \forall i\in[k]\bigr].
\end{aligned}
\]
Let $\Constraints$ consist of all constraints $C_{\mathbf t,\mathbf b}$ with positive weight. Since the sets $B_t^\pm$ partition $\sn$, the constraint weights sum to one.

We first show that $\val_Q(\Phi)\leq1-2\delta$. Consider an arbitrary Boolean assignment $\psi:V\to\{-1,+1\}$. For each $i\in[k]$, define a map $f_i:\sn\to\{-1,+1\}$ by
\[
  f_i(x):=b\,\psi(u_{i,t})
  \qquad\text{if }x\in B_t^b.
\]
By construction, each $f_i$ is measurable and folded. Moreover, whenever $X_i\in B_{t_i}^{b_i}$ for every $i\in[k]$,
\[
  \psi(C_{\mathbf t,\mathbf b})
  =(f_1(X_1),\ldots,f_k(X_k)).
\]
Then the total weight of the constraints weakly violated by $\psi$ is
\begin{align*}
  \sum_{\substack{\mathbf t,\mathbf b:\\
  \psi(C_{\mathbf t,\mathbf b})\notin Q}}
  w_{\mathbf t,\mathbf b}
  &=
  \Pr_{(X_1,\ldots,X_k)\sim R}
  \bigl[(f_1(X_1),\ldots,f_k(X_k))\notin Q\bigr]\\
  &\geq
  \Pr_{(X_1,\ldots,X_k)\sim R}
  \bigl[f_i(X_i)=a_i^\star\ \forall i\in[k]\bigr]\\
  &\geq2\delta.
\end{align*}
Since $\psi$ was arbitrary, $\val_Q(\Phi)\leq1-2\delta$.

We next construct a feasible basic SDP solution of value at least $1-\epsilon$. Extend the ambient space by a collection of orthonormal vectors
\[
  \{v_0\}\cup\{e_{i,t}:i\in[k],\ t\in[M]\},
\]
all orthogonal to the original ambient space $\R^n$. We use $v_0$ as the truth vector and assign to each variable $u_{i,t}$ the unit vector
\[
  v(u_{i,t})
  :=\sqrt{1-\epsilon/2}\,z_t
  +\sqrt{\epsilon/2}\,e_{i,t}.
\]
By construction, $\langle v(u_{i,t}),v_0\rangle=0$ for every $i\in[k]$ and $t\in[M]$. Moreover, the span of the assigned vectors and $v_0$ has dimension at most $|V|+1$, so the vectors can be represented in the dimension required by \Cref{def: basic sdp}.

Fix a constraint $C=C_{\mathbf t,\mathbf b}\in\Constraints$ and write
\[
  x_i:=b_i\cdot u_{i,t_i},
  \qquad
  \widehat z_i:=b_i z_{t_i}
  \qquad(i\in[k]).
\]
Since the underlying variables belong to distinct parts, for every $i<j$,
\[
  \langle v(x_i),v(x_j)\rangle
  =(1-\epsilon/2)\langle\widehat z_i,\widehat z_j\rangle.
\]
For the constraint $C$, define the moment discrepancies by
\[
  \Delta_{C,ij}
  :=\langle v(x_i),v(x_j)\rangle
  -(1-\epsilon/2)G^\lambda_{ij}
  \qquad(i<j).
\]

Since $C$ has positive weight, there exists a realization $({w_1},\ldots,{w_k})$ of $R$ such that ${w_i}\in B_{t_i}^{b_i}$ for every $i\in[k]$. In particular, $\|\widehat z_i-{w_i}\|_2\leq\eta$ and $\langle {w_i},{w_j}\rangle=G^\lambda_{ij}$. Hence
\begin{align*}
  |\Delta_{C,ij}|
  &=(1-\epsilon/2)
  \bigl|\langle\widehat z_i,\widehat z_j\rangle
  -\langle {w_i},{w_j}\rangle\bigr|\\
  &\leq(1-\epsilon/2)
  \bigl(\|\widehat z_i-{w_i}\|_2
  +\|\widehat z_j-{w_j}\|_{{2}}\bigr)\\
  &\leq2\eta.
\end{align*}
Consequently,
\[
  \sum_{i<j}|\Delta_{C,ij}|
  \leq2\eta\binom{k}{2}
  =\frac{\epsilon}{2}.
\]

To correct these discrepancies, define a distribution on the Boolean tuples $a\in\{-1,+1\}^k$ by
\begin{equation}
\label{eq: fourier repaired local distribution}
  \nu_C(a)
  :=(1-\epsilon/2)\lambda(a)
  +2^{-k}\left(
    \frac{\epsilon}{2}+\sum_{i<j}\Delta_{C,ij}a_i a_j
  \right),
\end{equation}
where $\lambda(a)=0$ for $a\notin P$. The basic SDP solution for $\Phi$ is given by
\[
\begin{aligned}
  \text{Vector assignment:}\qquad
  v(u_{i,t})
  &=\sqrt{1-\epsilon/2}\,z_t
  +\sqrt{\epsilon/2}\,e_{i,t},
  &&i\in[k],\ t\in[M],\\
  v(\overline u)
  &=-v(u),
  &&u\in V,\\
  v(b)
  &=bv_0,
  &&b\in\{-1,+1\},\\
  \text{Local SDP distributions:}\qquad
  \lambda_C(\tau)
  &=\nu_C(\tau(C)),
  &&C\in\Constraints,\ \tau\in\mathcal A_C,\\
  \text{Local SDP errors:}\qquad
  \epsilon_C
  &=\sum_{\substack{\tau\in\mathcal A_C\\
  \tau(C)\notin P}}\lambda_C(\tau),
  &&C\in\Constraints.
\end{aligned}
\]

We verify that this is a feasible basic SDP solution. Since every constraint contains distinct underlying variables, the map $\tau\mapsto\tau(C)$ is a bijection from $\mathcal A_C$ to $\{-1,+1\}^k$. Thus, it suffices to verify that $\nu_C$ is a probability distribution satisfying the moment constraints and having mass at most $\epsilon$ outside $P$.

First, by the bound on the discrepancies,
\[
  \nu_C(a)
  \geq2^{-k}\left(
    \frac{\epsilon}{2}-\sum_{i<j}|\Delta_{C,ij}|
  \right)
  \geq0.
\]
Since every nonconstant Boolean character sums to zero over $\{-1,+1\}^k$,
\[
  \sum_{a\in\{-1,+1\}^k}\nu_C(a)
  =(1-\epsilon/2)+\epsilon/2
  =1.
\]
Hence $\nu_C$ is a probability distribution.

Next, by orthogonality of the Boolean characters and the balancedness of $\lambda$, its first and second moments satisfy
\begin{align*}
  \text{(First moments)}\qquad
  \E_{a\sim\nu_C}[a_i]
  &=(1-\epsilon/2)\E_{a\sim\lambda}[a_i]\\
  &=0
  =\langle v(x_i),v_0\rangle,\\
  \text{(Second moments)}\qquad
  \E_{a\sim\nu_C}[a_i a_j]
  &=(1-\epsilon/2)G^\lambda_{ij}+\Delta_{C,ij}\\
  &=\langle v(x_i),v(x_j)\rangle
  \qquad(i<j).
\end{align*}
The diagonal second-moment constraints for $\E[a_ia_i]$ hold since $a_i^2=1$ and $v(x_i)$ is a unit vector.

Finally, the second term in \eqref{eq: fourier repaired local distribution} is nonnegative and has total mass $\epsilon/2$. Since $\lambda$ is supported on $P$, the local SDP error satisfies
\[
  \epsilon_C
  =\Pr_{a\sim\nu_C}[a\notin P]
  \leq\frac{\epsilon}{2}
  \leq\epsilon.
\]
This holds for every $C\in\Constraints$. Therefore, the weighted average SDP error is at most $\epsilon$, and $\sdpval(\Phi)\geq1-\epsilon$.

It remains to convert the weighted instance $\Phi$ into an unweighted instance. Approximate the probability weight vector $w=(w_{\mathbf t,\mathbf b})_{\mathbf t,\mathbf b}$ by a rational probability vector ${\widetilde w}$ such that
\[
  \supp({\widetilde w})\subseteq\supp(w),
  \qquad
  \|{\widetilde w}-w\|_1<\delta.
\]
For any Boolean assignment $\psi$, let $\mathcal B_\psi$ denote the set of constraints weakly violated by $\psi$. Since $w(\mathcal B_\psi)\geq2\delta$,
\[
  {\widetilde w}(\mathcal B_\psi)
  \geq w(\mathcal B_\psi)-\|{\widetilde w}-w\|_1
  >\delta.
\]
Replacing each constraint by a number of copies proportional to its rational weight yields a finite unweighted instance $\Phi_\epsilon$. Every Boolean assignment violates at least a $\delta$ fraction of its weak constraints, while the same vector assignment and local SDP distributions give a feasible basic SDP solution with average error at most $\epsilon$. Thus,
\[
  \sdpval(\Phi_\epsilon)\geq1-\epsilon,
  \qquad
  \val_Q(\Phi_\epsilon)\leq1-\delta.
  \qedhere
\]
\end{proof}

The auxiliary pairwise-orthogonal padding directions and moment correction above are analogous to the discretize-and-pad construction in \cite[Section~3.3 and Appendix~A.1]{brakensiek2026new}: they repair the local moments after discretization while increasing the average SDP error by at most \(\epsilon\).

\section{Applications to Small-Arity Boolean Predicates}
\label{sec: small arity predicates}
Austrin, Håstad, and Martinsson (AHM)~\cite{austrin2026usefulness} studied the \emph{promise-usefulness} of Boolean predicates. Following their terminology, a nonempty predicate \(P\subsetneq\{-1,+1\}^k\) is fiPCSP-useful if there exists a weak predicate \(Q\) with \(P\subseteq Q\subsetneq\{-1,+1\}^k\) such that fiPCSP(P, Q) is solvable in polynomial time. Otherwise, \(P\) is fiPCSP-useless. They classified the fiPCSP-usefulness of all nonempty proper Boolean predicates of arity at most four and almost all such predicates of arity five, assuming \(\mathrm{P}\neq\mathrm{NP}\).

We apply \Cref{thm: no robust algo from interior R} to three collections of predicates from their classification~\cite[Tables~14, 21, and~22]{austrin2026usefulness}. We retain the AHM table and row numbers for reference and represent Boolean signs as bits via $0\leftrightarrow+1$ and $1\leftrightarrow-1$.

For each displayed predicate $P$, we test the balanced interior inductive condition of \Cref{def: inductive predicate}. In the ``Type'' column, \emph{interior} means $P$ is balanced interior inductive, \emph{boundary} means $P$ is balanced boundary inductive, and \emph{non-inductive} means that no balanced inductive witness exists. A \(\checkmark\) means that our construction gives finite basic SDP integrality gaps, and hence robust UG-hardness of $\fiPCSP(P,Q)$, for every nontrivial \(Q\) where \(P\subseteq Q\subsetneq\{-1,+1\}^k\). A blank means that our criterion is silent; a \(\times\) means that a polynomial-time robust approximation algorithm for $\fiPCSP(P,Q)$ is known for some $Q$ satisfying $P\subseteq Q\subsetneq \{-1,+1\}^k$.

\subsection*{Arity-4 Predicates from AHM Table~14}
AHM Table~14 lists four predicates $P$ of arity 4 that are maximal fiPCSP-useful, admitting polynomial-time algorithms for $\fiPCSP(P,Q)$ for suitable weak predicates $Q\subsetneq \{-1,+1\}^4$. For rows 1 and 2, this follows from majority polymorphisms, and the majority-rounding algorithm of BGS further yields polynomial-time robust algorithms~\cite[Theorem~4.1]{brakensiek2023sdps}. For rows 3 and 4, polynomial-time solvability follows from parity polymorphisms. However, these predicates are also balanced interior inductive, so robust approximation for $\fiPCSP(P,Q)$ is UG-hard for every $Q$ where $P\subseteq Q\subsetneq\{-1,+1\}^4$. Thus, for these two predicates, polynomial-time solvability does not extend to robust approximation.

\begin{table}[H]
\centering
\footnotesize
\renewcommand{\arraystretch}{1.2}
\resizebox{\textwidth}{!}{%
\begin{tabular}{|c|p{0.55\textwidth}|c|c|}
\hline
Row & Predicate $P$ & Type & Robust UG-hardness \\
\hline
1 & \{\texttt{00**}, \texttt{01**}, \texttt{10**}\} & boundary & $\times$ \\
\hline
2 & \{\texttt{0000}, \texttt{0001}, \texttt{0010}, \texttt{0011}, \texttt{0100}, \texttt{0101}, \texttt{0110}, \texttt{1000}, \texttt{1001}, \texttt{1010}, \texttt{1100}\} & boundary & $\times$ \\
\hline
3 & \{\texttt{000*}, \texttt{011*}, \texttt{101*}, \texttt{110*}\} & interior & $\checkmark$ \\
\hline
4 & \{\texttt{0001}, \texttt{0010}, \texttt{0100}, \texttt{0111}, \texttt{1000}, \texttt{1011}, \texttt{1101}, \texttt{1110}\} & interior & $\checkmark$ \\
\hline
\end{tabular}%
}
\caption{Arity-$4$ predicates from \cite[Table~14]{austrin2026usefulness}; a~$\texttt{*}$ indicates a coordinate that is free to take either value.}
\label{tab: k4 ahm14}
\end{table}

\subsection*{Arity-5 Predicates from AHM Table~21}
AHM Table 21 lists the nine minimal arity-five predicates whose fiPCSP-usefulness was left unresolved by~\cite{austrin2026usefulness}. That is, for every predicate $P$ in the table, any nonempty strict subset $P'\subsetneq P$ is already known to be fiPCSP-useful. Among the predicates in the table, rows 3 and 8 are balanced interior inductive. Consequently, for every $Q$ satisfying $P\subseteq Q\subsetneq \{-1,+1\}^5$, robust approximation for $\fiPCSP(P,Q)$ is UG-hard. Our criterion is silent for the remaining rows.

\begin{table}[H]
\centering
\footnotesize
\renewcommand{\arraystretch}{1.2}
\resizebox{\textwidth}{!}{%
\begin{tabular}{|c|p{0.55\textwidth}|c|c|}
\hline
Row & Predicate $P$ & Type & Robust UG-hardness \\
\hline
1 & \{\texttt{00011}, \texttt{01101}, \texttt{01110}, \texttt{10011}, \texttt{10100}, \texttt{11000}\} & non-inductive &  \\
\hline
2 & \{\texttt{00110}, \texttt{00111}, \texttt{01001}, \texttt{01101}, \texttt{01110}, \texttt{10011}, \texttt{10100}, \texttt{11000}\} & boundary &  \\
\hline
3 & \{\texttt{00111}, \texttt{01001}, \texttt{01010}, \texttt{01101}, \texttt{01110}, \texttt{10011}, \texttt{10100}, \texttt{11000}\} & interior & $\checkmark$ \\
\hline
4 & \{\texttt{00110}, \texttt{01001}, \texttt{01100}, \texttt{01101}, \texttt{01110}, \texttt{10011}, \texttt{10100}, \texttt{11000}\} & non-inductive &  \\
\hline
5 & \{\texttt{00110}, \texttt{01010}, \texttt{01101}, \texttt{01111}, \texttt{10000}, \texttt{10011}, \texttt{10100}, \texttt{11000}\} & boundary &  \\
\hline
6 & \{\texttt{00110}, \texttt{01001}, \texttt{01101}, \texttt{01110}, \texttt{10001}, \texttt{10011}, \texttt{10100}, \texttt{11000}\} & non-inductive &  \\
\hline
7 & \{\texttt{00111}, \texttt{01010}, \texttt{01101}, \texttt{01110}, \texttt{10001}, \texttt{10011}, \texttt{10100}, \texttt{11000}\} & boundary &  \\
\hline
8 & \{\texttt{00111}, \texttt{01011}, \texttt{01100}, \texttt{01101}, \texttt{01110}, \texttt{10001}, \texttt{10010}, \texttt{10011}, \texttt{10100}, \texttt{11000}\} & interior & $\checkmark$ \\
\hline
9 & \{\texttt{00111}, \texttt{01000}, \texttt{01100}, \texttt{01110}, \texttt{01111}, \texttt{10000}, \texttt{10001}, \texttt{10011}, \texttt{10111}, \texttt{11000}\} & boundary &  \\
\hline
\end{tabular}%
}
\caption{Arity-$5$ predicates from \cite[Table~21]{austrin2026usefulness}.}
\label{tab: k5 min unknown}
\end{table}

\subsection*{Arity-5 Predicates from AHM Table~22}
AHM Table 22 lists the seven maximal arity-five predicates whose fiPCSP-usefulness was left unresolved by~\cite{austrin2026usefulness}. That is, for every predicate $P$ in the table, any strict superset \(P'\) satisfying \(P\subsetneq P'\subsetneq\{-1,+1\}^5\) is already known to be fiPCSP-useless. Rows 2, 4, 5, and 6 are balanced interior inductive and therefore, for every $Q$ satisfying $P\subseteq Q\subsetneq \{-1,+1\}^5$, robust approximation for $\fiPCSP(P,Q)$ is UG-hard. Our criterion is silent for the remaining rows.

\begin{table}[H]
\centering
\footnotesize
\renewcommand{\arraystretch}{1.2}
\resizebox{\textwidth}{!}{%
\begin{tabular}{|c|p{0.55\textwidth}|c|c|}
\hline
Row & Predicate $P$ & Type & Robust UG-hardness \\
\hline
1 & \{\texttt{00011}, \texttt{00110}, \texttt{00111}, \texttt{01001}, \texttt{01100}, \texttt{01101}, \texttt{01110}, \texttt{10011}, \texttt{10100}, \texttt{11000}\} & boundary &  \\
\hline
2 & \{\texttt{00011}, \texttt{00111}, \texttt{01001}, \texttt{01010}, \texttt{01100}, \texttt{01101}, \texttt{01110}, \texttt{10011}, \texttt{10100}, \texttt{11000}\} & interior & $\checkmark$ \\
\hline
3 & \{\texttt{00110}, \texttt{01010}, \texttt{01101}, \texttt{01111}, \texttt{10000}, \texttt{10011}, \texttt{10100}, \texttt{11000}\} & boundary &  \\
\hline
4 & \{\texttt{00101}, \texttt{00110}, \texttt{00111}, \texttt{01011}, \texttt{01100}, \texttt{01101}, \texttt{01110}, \texttt{10001}, \texttt{10010}, \texttt{10011}, \texttt{10100}, \texttt{11000}\} & interior & $\checkmark$ \\
\hline
5 & \{\texttt{00110}, \texttt{00111}, \texttt{01001}, \texttt{01011}, \texttt{01100}, \texttt{01101}, \texttt{01110}, \texttt{10001}, \texttt{10010}, \texttt{10011}, \texttt{10100}, \texttt{11000}\} & interior & $\checkmark$ \\
\hline
6 & \{\texttt{00111}, \texttt{01001}, \texttt{01011}, \texttt{01100}, \texttt{01110}, \texttt{10010}, \texttt{10011}, \texttt{10100}, \texttt{10101}, \texttt{11000}\} & interior & $\checkmark$ \\
\hline
7 & \{\texttt{00111}, \texttt{01000}, \texttt{01100}, \texttt{01110}, \texttt{01111}, \texttt{10000}, \texttt{10001}, \texttt{10011}, \texttt{10111}, \texttt{11000}\} & boundary &  \\
\hline
\end{tabular}%
}
\caption{Arity-$5$ predicates from \cite[Table~22]{austrin2026usefulness}.}
\label{tab: k5 max unknown}
\end{table}

The two checked arity-4 rows and the six checked arity-5 rows yield the following eight results.

\begin{corollary}
\label{thm: austrin new}
Let $P\subsetneq\{-1,+1\}^k$, where $k\in\{4,5\}$, be any of the following eight predicates:
\begin{itemize}
  \item rows 3 and 4 of AHM Table~14, displayed in
  \Cref{tab: k4 ahm14}
  \item rows 3 and 8 of AHM Table~21 and rows 2, 4, 5, and 6 of AHM
  Table~22, displayed in
  \Cref{tab: k5 min unknown,tab: k5 max unknown}.
\end{itemize}
Then \(P\) is balanced interior inductive. Hence, for every \(Q\) satisfying \(P\subseteq Q\subsetneq\{-1,+1\}^k\), there is a constant \(\delta=\delta(P)>0\) such that, for every \(0<\epsilon<1/2\), some finite instance \(\Phi_\epsilon\) satisfies
\[
  \sdpval(\Phi_\epsilon)\geq1-\epsilon,
  \qquad
  \val_Q(\Phi_\epsilon)\leq1-\delta.
\]
Consequently, robust approximation for $\fiPCSP(P,Q)$ is UG-hard.
\end{corollary}

\begin{proof}
For every listed $P$, Appendix~\ref{app: witnesses} gives an exact rational distribution $\lambda\in\Delta(P)$ and a coordinate ordering forming a balanced inductive witness with $\det G^\lambda>0$. Since $G^\lambda$ is positive semidefinite, the positive determinant certifies $G^\lambda\succ0$. Thus each predicate is balanced interior inductive, and \Cref{thm: no robust algo from interior R} applies.
\end{proof}

\paragraph{Reproducibility.}

All code used for the classifications, linear-program solves, exact rational Farkas certificates, and table generation (together with the input predicate families of \cite[Tables~14,~21, and~22]{austrin2026usefulness}) is publicly available at the \href{https://github.com/Shilun-Allan-Li/RHC-Inductive-Configuration-Verifier}{companion repository}\footnote{Repository link: \url{https://github.com/Shilun-Allan-Li/RHC-Inductive-Configuration-Verifier}}. Running the provided script regenerates the body and appendix tables from the predicate definitions and checks every coordinate ordering using exact rational arithmetic.

\section{Open problems}
\label{sec: open problems}

Our results leave several natural directions open. We highlight a boundary configuration problem and a joint sphere-Ramsey problem.

\subsection*{Density Sphere Ramsey for Regular Simplices}
For $k\geq 3$, let
\[
  ({X_2},\ldots,{X_k})\sim
  R\ \biggl(\underbrace{-\frac{1}{k-1},\ldots,-\frac{1}{k-1}}_{k-2\text{ parameters}}\biggr).
\]
Then \({X_1}:=\sum_{i=2}^k {X_i}\) is a unit vector, and \((-{X_1},{X_2},\ldots,{X_k})\) is a regular simplex with pairwise inner product $-1/(k-1)$. Indeed,
\[
  \|{X_1}\|^2
  =(k-1)+(k-1)(k-2)\left(-\frac1{k-1}\right)=1,
  \qquad
  \langle -{X_1},{X_i}\rangle=-\frac1{k-1}.
\]
BGS prove the corresponding qualitative sphere Ramsey statement \cite[Lemma~5.12]{brakensiek2023sdps}: for every sufficiently large \(n\) and every folded map \(f:\sn\to\{-1,+1\}\), {some realization $(v_2,\ldots,v_k)$, with $v_1:=\sum_{i=2}^k v_i$, satisfies}

\[
  f(v_2)=\cdots=f(v_k)=f(v_1)=+1.
\]

For a measurable folded map \(f\), let \(A:=f^{-1}(+1)\). The qualitative existence statement above, together with a compactness argument, implies that there exists a constant \(c(k)>0\) such that, for all sufficiently large \(n\),

\[
\mathbb{E}_{(X_2,\ldots,X_k)\sim R}
\left[
\prod_{i=2}^{k}\mathbf{1}_A(X_i)
\mathbf{1}_A\left(\sum_{i=2}^{k}X_i\right)
\right]\geq c(k).
\]

A natural open problem is to obtain an explicit lower bound for \(c(k)\) with good dependence on \(k\). The difficulty is that \(X_1\) is determined by \(X_2,\ldots,X_k\) rather than sampled from a nondegenerate spherical slice. Equivalently, the full regular-simplex Gram matrix is singular: this is a boundary inductive configuration, whereas the proof of \Cref{thm: k function reverse hypercontractivity} uses positive-definite conditional slices.

\subsection*{Joint Sphere Ramsey for Multiple Predicate Pairs}
Fix a truth vector $v_0\in\sn$. For a Boolean predicate $P$, a \emph{spherical $P$-configuration relative to $v_0$} consists of unit vectors $(v_1,\ldots,v_\ell)$ and a distribution $\lambda\in\Delta(P)$ satisfying
\[
  \langle v_i,v_0\rangle=\E_{a\sim\lambda}[a_i],,
  \qquad
  \langle v_i,v_j\rangle=\E_{a\sim\lambda}[a_i a_j]
  \quad (i,j\in[\ell]).
\]
A folded map $f:\sn\to\{-1,+1\}$ is \emph{idempotent relative to $v_0$} if $f(v_0)=+1$, and it \emph{respects} $(P,Q)$ relative to $v_0$ if every such configuration is mapped to a pattern in $Q$.

We call a finite family
\[
  \Gamma=\{(P_1,Q_1),\ldots,(P_m,Q_m)\}
\]
\emph{jointly sphere Ramsey} if, for sufficiently large $n$, for every truth vector $v_0\in\sn$, no folded map that is idempotent relative to $v_0$ respects every pair in $\Gamma$ relative to that same $v_0$. Equivalently, every such map produces an index $i$ and a spherical $P_i$-configuration relative to $v_0$ whose image pattern lies outside $Q_i$.

The basic open problem is to find general conditions under which a family is jointly sphere Ramsey, even when each pair separately is not. BGS give the following concrete test case~\cite[Section~7]{brakensiek2023sdps}. For
\[
  \Ham_k(S)
  :=\{a\in\{-1,+1\}^k:\#\{j:a_j=+1\}\in S\}
\]
and odd \(k,t\geq3\), let
\[
  \begin{aligned}
  P_1&=\Ham_k\!\left(\left\{\frac{k+1}{2}\right\}\right),
  &Q_1&=\Ham_k(\{0,1,\ldots,k-1\}),\\
  P_2&=\Ham_t(\{1\}),
  &Q_2&=\Ham_t(\{0,1,\ldots,t-2,t\}).
  \end{aligned}
\]

Each pair separately admits a folded map that respects it relative to a fixed truth vector. BGS ask whether the two-pair family \(\{(P_1,Q_1),(P_2,Q_2)\}\) is nevertheless jointly sphere Ramsey.

A natural question is whether there exist witness distributions \(\lambda_1\in\Delta(P_1)\) and \(\lambda_2\in\Delta(P_2)\) that yield a quantitative joint sphere Ramsey theorem. For \(i\in\{1,2\}\), let \(R_i^{v_0}\) denote the distribution obtained by sampling a spherical \(P_i\)-configuration witnessed by \(\lambda_i\) via a Haar-uniform orthogonal transformation fixing \(v_0\).

Is it possible to choose \(\lambda_1,\lambda_2\) and a constant \(\delta=\delta(k,t)>0\) such that, for all sufficiently large \(n\), every truth vector \(v_0\in \sn\), and every Borel measurable folded map \(f:\sn\to\{-1,+1\}\) with \(f(v_0)=+1\),

\[
\Pr_{\substack{
\mathbf v\sim R_1^{v_0}\\
\mathbf w\sim R_2^{v_0}
}}
\left[
f(\mathbf v)\notin Q_1
\ \text{or }
f(\mathbf w)\notin Q_2
\right]\geq\delta,
\]

where the two configurations are sampled independently and \(f\) acts coordinatewise?

More generally, it would be interesting to identify conditions on a family of predicate pairs under which such witness distributions exist, possibly allowing multiple witness distributions for each strong predicate. Such quantitative joint sphere Ramsey theorems could provide a geometric approach to extending the BGS robust dichotomy from a single predicate pair to multiple predicate pairs.

\subsection*{Subsequent AI-Assisted Observations}
The main results of this paper were all obtained in Spring 2026. In December 2026, we provided the manuscript to GPT-6.2 Astra (Open AI), which suggested an alternative approach to multivariate reverse hypercontractivity on the sphere via comparison with correlated Gaussian distributions. The proposed argument would extend \Cref{thm: k function reverse hypercontractivity} to arbitrary positive definite correlation matrices \(G\), without the inductive configuration assumption.

The AI-assisted discovery also suggested a finite Ramsey argument for establishing the joint sphere Ramsey property of the above two-pair family using multiple nonuniform witness distributions. These arguments have not been fully verified by the authors and are not incorporated into the main results of this paper. The authors intend to report these findings separately following further review and refinement.

\section{Acknowledgments}
We are grateful to Xianghong Chen (Sun Yat-sen University) for useful discussions about multivariate reverse hypercontractivity on the sphere. We employed Claude Sonnet 4.6 (Anthropic) and Codex 5.5 (OpenAI) for numerically verifying bounds, and proof checking. We take full responsibility for the correctness, originality, and accuracy of the manuscript.

\bibliography{main}

@inproceedings{regev2011quantum,
  title={Quantum one-way communication can be exponentially stronger than classical communication},
  author={Regev, Oded and Klartag, Bo'az},
  booktitle={Proceedings of the forty-third annual ACM symposium on Theory of computing},
  pages={31--40},
  year={2011}
}

@book{muller2006spherical,
  title={Spherical harmonics},
  author={M{\"u}ller, Claus},
  volume={17},
  year={2006},
  publisher={Springer}
}

@article{beckner1992sobolev,
  title={Sobolev inequalities, the {P}oisson semigroup, and analysis on the sphere {S}n.},
  author={Beckner, William},
  journal={Proceedings of the National Academy of Sciences},
  volume={89},
  number={11},
  pages={4816--4819},
  year={1992},
  publisher={National Acad Sciences}
}

@article{mossel2013reverse,
  title={On reverse hypercontractivity},
  author={Mossel, Elchanan and Oleszkiewicz, Krzysztof and Sen, Arnab},
  journal={Geometric and Functional Analysis},
  volume={23},
  number={3},
  pages={1062--1097},
  year={2013},
  publisher={Springer}
}

@book{hardy1952inequalities,
  title={Inequalities},
  author={Hardy, Godfrey Harold and Littlewood, John Edensor and P{\'o}lya, George},
  year={1952},
  publisher={Cambridge University Press}
}

@article{gross1975logarithmic,
  title={Logarithmic {S}obolev inequalities},
  author={Gross, Leonard},
  journal={American Journal of Mathematics},
  volume={97},
  number={4},
  pages={1061--1083},
  year={1975},
  publisher={JSTOR}
}

@inproceedings{bonami1970etude,
  title={{\'E}tude des coefficients de Fourier des fonctions de Lp(G)},
  author={Bonami, Aline},
  booktitle={Annales de l'institut Fourier},
  volume={20},
  pages={335--402},
  year={1970}
}

@article{beckner1975inequalities,
  title={Inequalities in {F}ourier analysis},
  author={Beckner, William},
  journal={Annals of Mathematics},
  volume={102},
  number={1},
  pages={159--182},
  year={1975},
  publisher={JSTOR}
}

@article{frankl1987forbidden,
  title={Forbidden intersections},
  author={Frankl, Peter and R{\"o}dl, Vojt{\v{e}}ch},
  journal={Transactions of the American Mathematical Society},
  volume={300},
  number={1},
  pages={259--286},
  year={1987}
}

@misc{benabbas2012isoperimetric,
  title={An isoperimetric inequality for the {H}amming cube with applications for integrality gaps in degree-bounded graphs},
  author={Benabbas, Siavosh and Hatami, Hamed and Magen, Avner},
  year={2012},
  note={Unpublished manuscript}
}

@article{matouvsek1995ramsey,
  title={On {R}amsey sets in spheres},
  author={Matou{\v{s}}ek, Ji{\v{r}}{\'\i} and R{\"o}dl, Vojt{\v{e}}ch},
  journal={Journal of Combinatorial Theory, Series A},
  volume={70},
  number={1},
  pages={30--44},
  year={1995},
  publisher={Elsevier}
}

@article{brakensiek2023sdps,
  author={Brakensiek, Joshua and Guruswami, Venkatesan and Sandeep, Sai},
  title={{SDPs} and Robust Satisfiability of Promise {CSP}},
  journal={Discrete Analysis},
  year={2025},
  pages={1--80},
  month=sep,
  doi={10.19086/da.143808},
  url={https://doi.org/10.19086/da.143808},
  note={Article No.~14; preliminary version appeared in STOC 2023, pp.~609--622}
}

@inproceedings{raghavendra2008optimal,
  title={Optimal algorithms and inapproximability results for every {CSP}?},
  author={Raghavendra, Prasad},
  booktitle={Proceedings of the 40th Annual {ACM} Symposium on Theory of Computing ({STOC})},
  pages={245--254},
  year={2008},
  publisher={ACM},
  doi={10.1145/1374376.1374414},
  url={https://doi.org/10.1145/1374376.1374414}
}

@inproceedings{zwick1998finding,
  title={Finding almost-satisfying assignments},
  author={Zwick, Uri},
  booktitle={Proceedings of the 30th annual ACM symposium on Theory of computing},
  pages={551--560},
  year={1998}
}

@inproceedings{raz1999exponential,
  title={Exponential separation of quantum and classical communication complexity},
  author={Raz, Ran},
  booktitle={Proceedings of the thirty-first annual ACM symposium on Theory of computing},
  pages={358--367},
  year={1999}
}

@inproceedings{khot2002power,
  title={On the power of unique 2-prover 1-round games},
  author={Khot, Subhash},
  booktitle={Proceedings of the thiry-fourth annual ACM symposium on Theory of computing},
  pages={767--775},
  year={2002}
}

@inproceedings{guruswami2025density,
  title={Density {F}rankl--{R}{\"o}dl on the Sphere},
  author={Guruswami, Venkatesan and Li, Shilun},
  booktitle={Approximation, Randomization, and Combinatorial Optimization. Algorithms and Techniques (APPROX/RANDOM 2025)},
  pages={44:1--44:18},
  year={2025},
  series={Leibniz International Proceedings in Informatics (LIPIcs)},
  volume={353},
  publisher={Schloss Dagstuhl--Leibniz-Zentrum f{\"u}r Informatik},
  doi={10.4230/LIPIcs.APPROX/RANDOM.2025.44},
  url={https://arxiv.org/abs/2505.09839},
  eprint={2505.09839},
  archivePrefix={arXiv},
  note={The analytic statements and lemma numbering cited here follow the revised full version, arXiv:2505.09839}
}

@article{borell1982positivity,
  title={Positivity improving operators and hypercontractivity},
  author={Borell, Christer},
  journal={Mathematische Zeitschrift},
  volume={180},
  number={3},
  pages={225--234},
  year={1982},
  publisher={Springer}
}

@inproceedings{brakensiek2026new,
  title={New Algorithms and Hardness Results for Robust Satisfiability of (Promise) {CSPs}},
  author={Brakensiek, Joshua and Ciardo, Lorenzo and Guruswami, Venkatesan and Potechin, Aaron and {\v{Z}}ivn{\'y}, Stanislav},
  booktitle={Proceedings of the 2026 Annual {ACM-SIAM} Symposium on Discrete Algorithms ({SODA})},
  pages={3965--3977},
  year={2026},
  publisher={Society for Industrial and Applied Mathematics},
  doi={10.1137/1.9781611978971.145},
  url={https://arxiv.org/abs/2602.10368},
  eprint={2602.10368},
  archivePrefix={arXiv},
  primaryClass={cs.DS},
  note={Full version available as arXiv:2602.10368}
}

@inproceedings{austrin2026usefulness,
  title={On the Usefulness of Promises},
  author={Austrin, Per and H{\aa}stad, Johan and Martinsson, Bj{\"o}rn},
  booktitle={Proceedings of the 2026 Annual ACM-SIAM Symposium on Discrete Algorithms (SODA)},
  pages={6332--6378},
  year={2026},
  organization={SIAM}
}

@article{austrin20172+varepsilon,
  title={(2+$\varepsilon$)-Sat Is NP-hard},
  author={Austrin, Per and Guruswami, Venkatesan and H{\aa}stad, Johan},
  journal={SIAM Journal on Computing},
  volume={46},
  number={5},
  pages={1554--1573},
  year={2017},
  publisher={SIAM}
}

@article{brakensiek2021promise,
  title={Promise constraint satisfaction: Algebraic structure and a symmetric Boolean dichotomy},
  author={Brakensiek, Joshua and Guruswami, Venkatesan},
  journal={SIAM Journal on computing},
  volume={50},
  number={6},
  pages={1663--1700},
  year={2021},
  publisher={SIAM}
}

@article{barto2021algebraic,
  title={Algebraic approach to promise constraint satisfaction},
  author={Barto, Libor and Bul{\'\i}n, Jakub and Krokhin, Andrei and Opr{\v{s}}al, Jakub},
  journal={Journal of the ACM (JACM)},
  volume={68},
  number={4},
  pages={1--66},
  year={2021},
  publisher={ACM New York, NY}
}

@article{krokhin2022invitation,
  title={An invitation to the promise constraint satisfaction problem},
  author={Krokhin, Andrei and Opr{\v{s}}al, Jakub},
  journal={ACM SIGLOG News},
  volume={9},
  number={3},
  pages={30--59},
  year={2022},
  publisher={ACM New York, NY, USA}
}
\bibliographystyle{alpha}

\appendix
\section{Exact Witnesses for the Small-Arity Classifications}
\label{app: witnesses}

For each interior or boundary row of \Cref{tab: k4 ahm14,tab: k5 min unknown,tab: k5 max unknown}, we give an exact witness distribution \(\lambda\in\Delta(P)\), a coordinate ordering, the staircase parameters \((r_1,\ldots,r_{k-1})\), and \(\det G^\lambda\). Since $G^\lambda$ is positive semidefinite by \Cref{def: balanced distribution}, a positive determinant certifies that the balanced inductive witness is interior. For the boundary and non-inductive rows, the classifications are verified by the code in the companion repository, which exhaustively checks all \(k!\) coordinate orderings using exact rational arithmetic. For each boundary row, the computation verifies that no interior witness exists, while for each non-inductive row, it certifies that no balanced inductive witness exists for any coordinate ordering. For brevity, we display only the rational Farkas certificate for the identity ordering of each non-inductive row. Only positive weights are shown, and every value is exact.

\begingroup
\footnotesize
\setlength{\tabcolsep}{3pt}
\renewcommand{\arraystretch}{1.1}
\begin{longtable}{|c|c|>{\raggedright\arraybackslash}p{0.22\textwidth}|l|c|l|l|}
\caption{Exact witnesses for the inductive rows of \Cref{tab: k4 ahm14}.}
\label{app-tab: k4 ahm14 witnesses}\\
\hline
Row & Type & Predicate $P$ & \shortstack{$\lambda$\\(positive support)} & Order & $r$ & $\det G^\lambda$ \\
\hline
\endfirsthead
\multicolumn{7}{c}{\tablename\ \thetable\ -- \emph{continued from previous page}}\\
\hline
Row & Type & Predicate $P$ & \shortstack{$\lambda$\\(positive support)} & Order & $r$ & $\det G^\lambda$ \\
\hline
\endhead
\hline
\multicolumn{7}{r}{\emph{continued on next page}}\\
\endfoot
\hline
\endlastfoot
1 & boundary & \{\texttt{0000}, \texttt{0001}, \texttt{0010}, \texttt{0011}, \texttt{0100}, \texttt{0101}, \texttt{0110}, \texttt{0111}, \texttt{1000}, \texttt{1001}, \texttt{1010}, \texttt{1011}\} & \(\begin{aligned}[t]  \text{\texttt{0111}} &{}: 1/2 \\\\  \text{\texttt{1000}} &{}: 1/2 \\\\ \end{aligned}\) & identity & $\begin{aligned}[t] r_{1} &= -1 \\ r_{2} &= 1 \\ r_{3} &= 1 \end{aligned}$ & $0$ \\
\hline
2 & boundary & \{\texttt{0000}, \texttt{0001}, \texttt{0010}, \texttt{0011}, \texttt{0100}, \texttt{0101}, \texttt{0110}, \texttt{1000}, \texttt{1001}, \texttt{1010}, \texttt{1100}\} & \(\begin{aligned}[t]  \text{\texttt{0011}} &{}: 1/6 \\\\  \text{\texttt{0101}} &{}: 1/6 \\\\  \text{\texttt{0110}} &{}: 1/6 \\\\  \text{\texttt{1001}} &{}: 1/6 \\\\  \text{\texttt{1010}} &{}: 1/6 \\\\  \text{\texttt{1100}} &{}: 1/6 \\\\ \end{aligned}\) & identity & $\begin{aligned}[t] r_{1} &= -1/3 \\ r_{2} &= -1/3 \\ r_{3} &= -1/3 \end{aligned}$ & $0$ \\
\hline
3 & interior & \{\texttt{0000}, \texttt{0001}, \texttt{0110}, \texttt{0111}, \texttt{1010}, \texttt{1011}, \texttt{1100}, \texttt{1101}\} & \(\begin{aligned}[t]  \text{\texttt{0000}} &{}: 1/9 \\\\  \text{\texttt{0001}} &{}: 5/36 \\\\  \text{\texttt{0110}} &{}: 5/36 \\\\  \text{\texttt{0111}} &{}: 1/9 \\\\  \text{\texttt{1010}} &{}: 5/36 \\\\  \text{\texttt{1011}} &{}: 1/9 \\\\  \text{\texttt{1100}} &{}: 1/9 \\\\  \text{\texttt{1101}} &{}: 5/36 \\\\ \end{aligned}\) & identity & $\begin{aligned}[t] r_{1} &= 0 \\ r_{2} &= 0 \\ r_{3} &= -1/9 \end{aligned}$ & $\frac{80}{81}$ \\
\hline
4 & interior & \{\texttt{0001}, \texttt{0010}, \texttt{0100}, \texttt{0111}, \texttt{1000}, \texttt{1011}, \texttt{1101}, \texttt{1110}\} & \(\begin{aligned}[t]  \text{\texttt{0001}} &{}: 7/54 \\\\  \text{\texttt{0010}} &{}: 7/54 \\\\  \text{\texttt{0100}} &{}: 7/54 \\\\  \text{\texttt{0111}} &{}: 1/9 \\\\  \text{\texttt{1000}} &{}: 1/9 \\\\  \text{\texttt{1011}} &{}: 7/54 \\\\  \text{\texttt{1101}} &{}: 7/54 \\\\  \text{\texttt{1110}} &{}: 7/54 \\\\ \end{aligned}\) & identity & $\begin{aligned}[t] r_{1} &= 1/27 \\ r_{2} &= -1/27 \\ r_{3} &= -1/27 \end{aligned}$ & $\frac{175616}{177147}$ \\
\hline
\end{longtable}

\newpage
\footnotesize
\setlength{\tabcolsep}{3pt}
\renewcommand{\arraystretch}{1.1}
\begin{longtable}{|c|c|>{\raggedright\arraybackslash}p{0.22\textwidth}|l|c|l|l|}
\caption{Exact witnesses for the inductive rows of \Cref{tab: k5 min unknown}; non-inductive rows are omitted.}
\label{app-tab: k5 min unknown witnesses}\\
\hline
Row & Type & Predicate $P$ & \shortstack{$\lambda$\\(positive support)} & Order & $r$ & $\det G^\lambda$ \\
\hline
\endfirsthead
\multicolumn{7}{c}{\tablename\ \thetable\ -- \emph{continued from previous page}}\\
\hline
Row & Type & Predicate $P$ & \shortstack{$\lambda$\\(positive support)} & Order & $r$ & $\det G^\lambda$ \\
\hline
\endhead
\hline
\multicolumn{7}{r}{\emph{continued on next page}}\\
\endfoot
\hline
\endlastfoot
2 & boundary & \{\texttt{00110}, \texttt{00111}, \texttt{01001}, \texttt{01101}, \texttt{01110}, \texttt{10011}, \texttt{10100}, \texttt{11000}\} & \(\begin{aligned}[t]  \text{\texttt{00111}} &{}: 1/6 \\\\  \text{\texttt{01001}} &{}: 1/6 \\\\  \text{\texttt{01110}} &{}: 1/6 \\\\  \text{\texttt{10011}} &{}: 1/6 \\\\  \text{\texttt{10100}} &{}: 1/6 \\\\  \text{\texttt{11000}} &{}: 1/6 \\\\ \end{aligned}\) & $(1,2,4,3,5)$ & $\begin{aligned}[t] r_{1} &= -1/3 \\ r_{2} &= -1/3 \\ r_{3} &= 1/3 \\ r_{4} &= -1/3 \end{aligned}$ & $0$ \\
\hline
3 & interior & \{\texttt{00111}, \texttt{01001}, \texttt{01010}, \texttt{01101}, \texttt{01110}, \texttt{10011}, \texttt{10100}, \texttt{11000}\} & \(\begin{aligned}[t]  \text{\texttt{00111}} &{}: 1/6 \\\\  \text{\texttt{01001}} &{}: 1/12 \\\\  \text{\texttt{01010}} &{}: 1/12 \\\\  \text{\texttt{01101}} &{}: 1/12 \\\\  \text{\texttt{01110}} &{}: 1/12 \\\\  \text{\texttt{10011}} &{}: 1/6 \\\\  \text{\texttt{10100}} &{}: 1/6 \\\\  \text{\texttt{11000}} &{}: 1/6 \\\\ \end{aligned}\) & identity & $\begin{aligned}[t] r_{1} &= -1/3 \\ r_{2} &= -1/3 \\ r_{3} &= 0 \\ r_{4} &= 1/3 \end{aligned}$ & $\frac{32}{243}$ \\
\hline
5 & boundary & \{\texttt{00110}, \texttt{01010}, \texttt{01101}, \texttt{01111}, \texttt{10000}, \texttt{10011}, \texttt{10100}, \texttt{11000}\} & \(\begin{aligned}[t]  \text{\texttt{01111}} &{}: 1/2 \\\\  \text{\texttt{10000}} &{}: 1/2 \\\\ \end{aligned}\) & identity & $\begin{aligned}[t] r_{1} &= -1 \\ r_{2} &= 1 \\ r_{3} &= 1 \\ r_{4} &= 1 \end{aligned}$ & $0$ \\
\hline
7 & boundary & \{\texttt{00111}, \texttt{01010}, \texttt{01101}, \texttt{01110}, \texttt{10001}, \texttt{10011}, \texttt{10100}, \texttt{11000}\} & \(\begin{aligned}[t]  \text{\texttt{00111}} &{}: 1/6 \\\\  \text{\texttt{01010}} &{}: 1/6 \\\\  \text{\texttt{01101}} &{}: 1/6 \\\\  \text{\texttt{10011}} &{}: 1/6 \\\\  \text{\texttt{10100}} &{}: 1/6 \\\\  \text{\texttt{11000}} &{}: 1/6 \\\\ \end{aligned}\) & $(1,2,5,3,4)$ & $\begin{aligned}[t] r_{1} &= -1/3 \\ r_{2} &= -1/3 \\ r_{3} &= 1/3 \\ r_{4} &= -1/3 \end{aligned}$ & $0$ \\
\hline
8 & interior & \{\texttt{00111}, \texttt{01011}, \texttt{01100}, \texttt{01101}, \texttt{01110}, \texttt{10001}, \texttt{10010}, \texttt{10011}, \texttt{10100}, \texttt{11000}\} & \(\begin{aligned}[t]  \text{\texttt{00111}} &{}: 5/33 \\\\  \text{\texttt{01011}} &{}: 5/33 \\\\  \text{\texttt{01100}} &{}: 7/66 \\\\  \text{\texttt{01101}} &{}: 1/22 \\\\  \text{\texttt{01110}} &{}: 1/22 \\\\  \text{\texttt{10001}} &{}: 1/22 \\\\  \text{\texttt{10010}} &{}: 1/22 \\\\  \text{\texttt{10011}} &{}: 7/66 \\\\  \text{\texttt{10100}} &{}: 5/33 \\\\  \text{\texttt{11000}} &{}: 5/33 \\\\ \end{aligned}\) & identity & $\begin{aligned}[t] r_{1} &= -13/33 \\ r_{2} &= -7/33 \\ r_{3} &= -7/33 \\ r_{4} &= 7/11 \end{aligned}$ & $\frac{179200}{4348377}$ \\
\hline
9 & boundary & \{\texttt{00111}, \texttt{01000}, \texttt{01100}, \texttt{01110}, \texttt{01111}, \texttt{10000}, \texttt{10001}, \texttt{10011}, \texttt{10111}, \texttt{11000}\} & \(\begin{aligned}[t]  \text{\texttt{00111}} &{}: 1/7 \\\\  \text{\texttt{01000}} &{}: 1/7 \\\\  \text{\texttt{01111}} &{}: 3/14 \\\\  \text{\texttt{10000}} &{}: 3/14 \\\\  \text{\texttt{10111}} &{}: 1/7 \\\\  \text{\texttt{11000}} &{}: 1/7 \\\\ \end{aligned}\) & identity & $\begin{aligned}[t] r_{1} &= -3/7 \\ r_{2} &= -1/7 \\ r_{3} &= 1 \\ r_{4} &= 1 \end{aligned}$ & $0$ \\
\hline
\end{longtable}

\newpage
\footnotesize
\setlength{\tabcolsep}{3pt}
\renewcommand{\arraystretch}{1.1}
\begin{longtable}{|c|c|>{\raggedright\arraybackslash}p{0.22\textwidth}|l|c|l|l|}
\caption{Exact witnesses for the inductive rows of \Cref{tab: k5 max unknown}.}
\label{app-tab: k5 max unknown witnesses}\\
\hline
Row & Type & Predicate $P$ & \shortstack{$\lambda$\\(positive support)} & Order & $r$ & $\det G^\lambda$ \\
\hline
\endfirsthead
\multicolumn{7}{c}{\tablename\ \thetable\ -- \emph{continued from previous page}}\\
\hline
Row & Type & Predicate $P$ & \shortstack{$\lambda$\\(positive support)} & Order & $r$ & $\det G^\lambda$ \\
\hline
\endhead
\hline
\multicolumn{7}{r}{\emph{continued on next page}}\\
\endfoot
\hline
\endlastfoot
1 & boundary & \{\texttt{00011}, \texttt{00110}, \texttt{00111}, \texttt{01001}, \texttt{01100}, \texttt{01101}, \texttt{01110}, \texttt{10011}, \texttt{10100}, \texttt{11000}\} & \(\begin{aligned}[t]  \text{\texttt{00111}} &{}: 1/6 \\\\  \text{\texttt{01001}} &{}: 1/6 \\\\  \text{\texttt{01110}} &{}: 1/6 \\\\  \text{\texttt{10011}} &{}: 1/6 \\\\  \text{\texttt{10100}} &{}: 1/6 \\\\  \text{\texttt{11000}} &{}: 1/6 \\\\ \end{aligned}\) & $(1,2,4,3,5)$ & $\begin{aligned}[t] r_{1} &= -1/3 \\ r_{2} &= -1/3 \\ r_{3} &= 1/3 \\ r_{4} &= -1/3 \end{aligned}$ & $0$ \\
\hline
2 & interior & \{\texttt{00011}, \texttt{00111}, \texttt{01001}, \texttt{01010}, \texttt{01100}, \texttt{01101}, \texttt{01110}, \texttt{10011}, \texttt{10100}, \texttt{11000}\} & \(\begin{aligned}[t]  \text{\texttt{00111}} &{}: 1/6 \\\\  \text{\texttt{01001}} &{}: 1/12 \\\\  \text{\texttt{01010}} &{}: 1/12 \\\\  \text{\texttt{01101}} &{}: 1/12 \\\\  \text{\texttt{01110}} &{}: 1/12 \\\\  \text{\texttt{10011}} &{}: 1/6 \\\\  \text{\texttt{10100}} &{}: 1/6 \\\\  \text{\texttt{11000}} &{}: 1/6 \\\\ \end{aligned}\) & identity & $\begin{aligned}[t] r_{1} &= -1/3 \\ r_{2} &= -1/3 \\ r_{3} &= 0 \\ r_{4} &= 1/3 \end{aligned}$ & $\frac{32}{243}$ \\
\hline
3 & boundary & \{\texttt{00110}, \texttt{01010}, \texttt{01101}, \texttt{01111}, \texttt{10000}, \texttt{10011}, \texttt{10100}, \texttt{11000}\} & \(\begin{aligned}[t]  \text{\texttt{01111}} &{}: 1/2 \\\\  \text{\texttt{10000}} &{}: 1/2 \\\\ \end{aligned}\) & identity & $\begin{aligned}[t] r_{1} &= -1 \\ r_{2} &= 1 \\ r_{3} &= 1 \\ r_{4} &= 1 \end{aligned}$ & $0$ \\
\hline
4 & interior & \{\texttt{00101}, \texttt{00110}, \texttt{00111}, \texttt{01011}, \texttt{01100}, \texttt{01101}, \texttt{01110}, \texttt{10001}, \texttt{10010}, \texttt{10011}, \texttt{10100}, \texttt{11000}\} & \(\begin{aligned}[t]  \text{\texttt{00111}} &{}: 5/33 \\\\  \text{\texttt{01011}} &{}: 5/33 \\\\  \text{\texttt{01100}} &{}: 7/66 \\\\  \text{\texttt{01101}} &{}: 1/22 \\\\  \text{\texttt{01110}} &{}: 1/22 \\\\  \text{\texttt{10001}} &{}: 1/22 \\\\  \text{\texttt{10010}} &{}: 1/22 \\\\  \text{\texttt{10011}} &{}: 7/66 \\\\  \text{\texttt{10100}} &{}: 5/33 \\\\  \text{\texttt{11000}} &{}: 5/33 \\\\ \end{aligned}\) & identity & $\begin{aligned}[t] r_{1} &= -13/33 \\ r_{2} &= -7/33 \\ r_{3} &= -7/33 \\ r_{4} &= 7/11 \end{aligned}$ & $\frac{179200}{4348377}$ \\
\hline
5 & interior & \{\texttt{00110}, \texttt{00111}, \texttt{01001}, \texttt{01011}, \texttt{01100}, \texttt{01101}, \texttt{01110}, \texttt{10001}, \texttt{10010}, \texttt{10011}, \texttt{10100}, \texttt{11000}\} & \(\begin{aligned}[t]  \text{\texttt{00111}} &{}: 5/33 \\\\  \text{\texttt{01011}} &{}: 5/33 \\\\  \text{\texttt{01100}} &{}: 7/66 \\\\  \text{\texttt{01101}} &{}: 1/22 \\\\  \text{\texttt{01110}} &{}: 1/22 \\\\  \text{\texttt{10001}} &{}: 1/22 \\\\  \text{\texttt{10010}} &{}: 1/22 \\\\  \text{\texttt{10011}} &{}: 7/66 \\\\  \text{\texttt{10100}} &{}: 5/33 \\\\  \text{\texttt{11000}} &{}: 5/33 \\\\ \end{aligned}\) & identity & $\begin{aligned}[t] r_{1} &= -13/33 \\ r_{2} &= -7/33 \\ r_{3} &= -7/33 \\ r_{4} &= 7/11 \end{aligned}$ & $\frac{179200}{4348377}$ \\
\hline
6 & interior & \{\texttt{00111}, \texttt{01001}, \texttt{01011}, \texttt{01100}, \texttt{01110}, \texttt{10010}, \texttt{10011}, \texttt{10100}, \texttt{10101}, \texttt{11000}\} & \(\begin{aligned}[t]  \text{\texttt{00111}} &{}: 1/6 \\\\  \text{\texttt{01001}} &{}: 5/66 \\\\  \text{\texttt{01011}} &{}: 1/11 \\\\  \text{\texttt{01100}} &{}: 1/11 \\\\  \text{\texttt{01110}} &{}: 5/66 \\\\  \text{\texttt{10010}} &{}: 5/66 \\\\  \text{\texttt{10011}} &{}: 1/11 \\\\  \text{\texttt{10100}} &{}: 1/11 \\\\  \text{\texttt{10101}} &{}: 5/66 \\\\  \text{\texttt{11000}} &{}: 1/6 \\\\ \end{aligned}\) & identity & $\begin{aligned}[t] r_{1} &= -1/3 \\ r_{2} &= -1/3 \\ r_{3} &= -1/33 \\ r_{4} &= 13/33 \end{aligned}$ & $\frac{12800}{107811}$ \\
\hline
7 & boundary & \{\texttt{00111}, \texttt{01000}, \texttt{01100}, \texttt{01110}, \texttt{01111}, \texttt{10000}, \texttt{10001}, \texttt{10011}, \texttt{10111}, \texttt{11000}\} & \(\begin{aligned}[t]  \text{\texttt{00111}} &{}: 1/7 \\\\  \text{\texttt{01000}} &{}: 1/7 \\\\  \text{\texttt{01111}} &{}: 3/14 \\\\  \text{\texttt{10000}} &{}: 3/14 \\\\  \text{\texttt{10111}} &{}: 1/7 \\\\  \text{\texttt{11000}} &{}: 1/7 \\\\ \end{aligned}\) & identity & $\begin{aligned}[t] r_{1} &= -3/7 \\ r_{2} &= -1/7 \\ r_{3} &= 1 \\ r_{4} &= 1 \end{aligned}$ & $0$ \\
\hline
\end{longtable}

\endgroup

For completeness, we define the feasibility system underlying the Farkas certificates. Fix a coordinate ordering and index the variables by $a\in P$. When treating the distribution as a vector, we write $\lambda=(\lambda(a))_{a\in P}$. The columns of $A_{\rm eq}$ are indexed by $a$, and its rows, in order, encode
\[
  \begin{aligned}
  \sum_{a\in P}\lambda(a)&=1,\qquad
  \sum_{a\in P}\lambda(a) a_i=0\quad(i\in[k]),\\
  \sum_{a\in P}\lambda(a)(a_i a_j-a_i a_{i+1})&=0
  \quad(1\leq i\leq k-2,\ i+2\leq j\leq k).
  \end{aligned}
\]
Thus $b_{\rm eq}=(1,0,\ldots,0)^\top$, and a balanced inductive witness for this ordering is exactly a solution of
\[
  A_{\rm eq}\lambda=b_{\rm eq},\qquad \lambda\geq0.
\]
Accordingly, $y^\top A_{\rm eq}\geq0$ and $y^\top b_{\rm eq}=-1$ certify infeasibility by Farkas' lemma.

\begin{table}[H]
\centering
\footnotesize
\renewcommand{\arraystretch}{1.1}
\begin{tabular}{|l|p{0.68\textwidth}|c|}
\hline
Source & Identity-order Farkas dual $y$ & Orders certified \\
\hline
\Cref{tab: k5 min unknown} row 1 & $(-1, 0, 1/2, 0, 5/2, 0, 1/2, 0, 0, -3/2, 0, -2)$ & $120/120$ \\
\hline
\Cref{tab: k5 min unknown} row 4 & $(-1, 0, 0, 0, 0, 3, 3/2, 0, -1/2, -5/2, 0, -1/2)$ & $120/120$ \\
\hline
\Cref{tab: k5 min unknown} row 6 & $(-1, -3, 0, -6, 0, 0, 0, 0, -2, -4, 0, -5)$ & $120/120$ \\
\hline
\end{tabular}
\caption{Exact rational Farkas certificates for the non-inductive rows of \Cref{tab: k5 min unknown}. Each displayed vector certifies infeasibility for the identity ordering. The generated file \texttt{classification\_certificates.json} records and exactly verifies a Farkas certificate for every coordinate ordering.}
\label{app-tab: farkas}
\end{table}

\end{document}